\documentclass[twoside,twocolumn,9pt]{article}
\usepackage{extsizes}
\usepackage[super,sort&compress,comma]{natbib} 
\usepackage[version=3]{mhchem}
\usepackage[left=1.5cm, right=1.5cm, top=1.785cm, bottom=2.0cm]{geometry}
\usepackage{balance}
\usepackage{mathptmx}
\usepackage{sectsty}
\usepackage{graphicx} 
\usepackage{lastpage}
\usepackage[format=plain,justification=justified,singlelinecheck=false,font={stretch=1.125,small,sf},labelfont=bf,labelsep=space]{caption}
\usepackage{float}
\usepackage{fancyhdr}
\usepackage{fnpos}
\usepackage[english]{babel}
\addto{\captionsenglish}{%
  
}
\usepackage{array}
\usepackage{droidsans}
\usepackage{charter}
\usepackage[T1]{fontenc}
\usepackage[usenames,dvipsnames]{xcolor}
\usepackage{setspace}
\usepackage[compact]{titlesec}
\usepackage{hyperref}

\definecolor{cream}{RGB}{200,200,200}

\usepackage{bm}
\usepackage{soul}
\usepackage[normalem]{ulem}
\usepackage{comment}
\soulregister\cite7
\soulregister\ref7
\usepackage{CJKutf8}
\usepackage{booktabs}
\usepackage{multirow}

\begin{document}

\pagestyle{fancy}
\thispagestyle{fancy}

\makeFNbottom
\makeatletter
\renewcommand\LARGE{\@setfontsize\LARGE{15pt}{17}}
\renewcommand\Large{\@setfontsize\Large{12pt}{14}}
\renewcommand\large{\@setfontsize\large{10pt}{12}}
\renewcommand\footnotesize{\@setfontsize\footnotesize{7pt}{10}}
\makeatother

\renewcommand{\thefootnote}{\fnsymbol{footnote}}
\renewcommand\footnoterule{\vspace*{1pt}%
\color{cream}\hrule width 3.5in height 0.4pt \color{black}\vspace*{5pt}} 
\setcounter{secnumdepth}{5}

\makeatletter 
\renewcommand\@biblabel[1]{#1}            
\renewcommand\@makefntext[1]%
{\noindent\makebox[0pt][r]{\@thefnmark\,}#1}
\makeatother 
\renewcommand{\figurename}{\small{Fig.}~}
\sectionfont{\sffamily\Large}
\subsectionfont{\normalsize}
\subsubsectionfont{\bf}
\setstretch{1.125} 
\setlength{\skip\footins}{0.8cm}
\setlength{\footnotesep}{0.25cm}
\setlength{\jot}{10pt}
\titlespacing*{\section}{0pt}{4pt}{4pt}
\titlespacing*{\subsection}{0pt}{15pt}{1pt}

\fancyhf{}
\fancyfoot[C]{\footnotesize\thepage}
\renewcommand{\headrulewidth}{0pt}
\renewcommand{\footrulewidth}{0pt}

\setlength{\arrayrulewidth}{1pt}
\setlength{\columnsep}{6.5mm}
\setlength\bibsep{1pt}

\makeatletter 
\newlength{\figrulesep} 
\setlength{\figrulesep}{0.5\textfloatsep} 

\newcommand{\topfigrule}{\vspace*{-1pt}%
\noindent{\color{cream}\rule[-\figrulesep]{\columnwidth}{1.5pt}} }

\newcommand{\botfigrule}{\vspace*{-2pt}%
\noindent{\color{cream}\rule[\figrulesep]{\columnwidth}{1.5pt}} }

\newcommand{\dblfigrule}{\vspace*{-1pt}%
\noindent{\color{cream}\rule[-\figrulesep]{\textwidth}{1.5pt}} }

\makeatother

\twocolumn[
  \begin{@twocolumnfalse}
    \sffamily
    \begin{center}
      {\LARGE\bfseries Lattice-vibrational effects on defect formation and dopant--vacancy association in acceptor-doped BaZrO$_3$: a stochastic self-consistent harmonic approximation study$^\dag$\par}
      \vspace{0.3cm}
      {\large
      Takuya Naruse$^{\ast}$\textit{$^{a}$}, 
 Yoshihiro Yamazaki\textit{$^{ac}$},
 and Susumu Fujii$^{\ast}$\textit{$^{ab}$}
      \par}
    \end{center}
    \vspace{0.15cm}
    {\normalsize\noindent\textbf{Abstract}\par\smallskip
    \noindent Achieving high proton conductivity in acceptor-doped perovskites requires an understanding of dopant solubility and distributions, which govern both proton concentration and diffusivity. Although the incorporation of dopants and their association with oxygen vacancies occur during high-temperature sintering, most previous first-principles studies have relied on static electronic energies without accounting for lattice vibrations that are important at high temperatures. Here, we systematically evaluate defect formation and association free energies in Al-, Ga-, Sc-, and Y-doped \ce{BaZrO3}, accounting for anharmonic lattice vibrations using the stochastic self-consistent harmonic approximation (SSCHA). At high temperatures, lattice vibrations raise the formation free energies for Al and Ga but lower those for Sc and Y, improving agreement with experimental solubility trends. For dopant--vacancy association, lattice vibrations have little effect for Al and Ga but substantially compensate for the negative static association energies for Sc and Y, nearly canceling them for Y. These dopant-dependent vibrational effects are closely linked to phonon-frequency shifts arising from lattice-volume changes and local bond stiffening upon association. Our results demonstrate the importance of vibrational free energies in the high-temperature defect chemistry of proton-conducting perovskites.\par}
    \vspace{0.6cm}
  \end{@twocolumnfalse}
]

\renewcommand*\rmdefault{bch}\normalfont\upshape
\rmfamily


\footnotetext{\textit{$^{a}$~Department of Materials, Kyushu University, Fukuoka 819-0395, Japan. E-mail: naruse.takuya.643@m.kyushu-u.ac.jp; fujii.susumu.878@m.kyushu-u.ac.jp
}}
\footnotetext{\textit{$^{b}$~Nanostructures Research Laboratory, Japan Fine Ceramics Center, Nagoya 456-8587, Japan.}}
\footnotetext{\textit{$^{c}$~Platform of Inter-/Transdisciplinary Energy Research (Q-PIT), Kyushu University, Fukuoka 819-0395, Japan.}}

\footnotetext{\dag~Supporting Information is provided at the end of this manuscript.}



\section{Introduction}
Proton-conducting oxides have attracted considerable attention as solid electrolytes for protonic ceramic fuel cells (PCFCs) and protonic ceramic electrolysis cells (PCECs), promising technologies for efficient electricity generation and hydrogen production at intermediate temperatures \cite{Iwahara1981,Kreuer2003,Norby2004,Duan2019,Liu2023,Yoshida2025}. 
Acceptor-doped \ce{BaZrO3}, a representative proton-conducting perovskite oxide \cite{Yamazaki2013}, has been widely investigated owing to its relatively high chemical stability and high proton conductivity. Its proton conductivity depends strongly on the dopant species and concentration \cite{Bohn2000a,Yamazaki2009,Fabbri2010,Han2015,Han2016,Gilardi2017,Han2018,Hyodo2020}, with 20~mol\% Y-doped \ce{BaZrO3} reported to exhibit a high total proton conductivity of approximately 0.01~S~cm$^{-1}$ at 450~$^\circ$C \cite{Yamazaki2009}.  In addition, a systematic comparison of nine rare-earth dopants in \ce{BaZrO3} at 20~mol\% doping revealed bulk conductivities ranging from approximately $10^{-4}$ to $3\times10^{-3}$~S~cm$^{-1}$ at 300~$^\circ$C \cite{Han2015,Han2016}, highlighting the importance of dopant selection for achieving high proton conductivity.

In \ce{BaZrO3}, substitution of trivalent acceptor dopants $D^{3+}$ for tetravalent Zr$^{4+}$ cations leads to the formation of oxygen vacancies for charge compensation, as expressed by the following reaction in Kr\"{o}ger--Vink notation \cite{Kroger1956}:
\begin{equation}
\label{eq:acceptor_doping}
\begin{split}
  D_2\mathrm{O}_3 +2\mathrm{Zr}_{\mathrm{Zr}}^{\times} +\mathrm{O}_{\mathrm{O}}^{\times}
  \rightarrow 2D_{\mathrm{Zr}}^{\prime} + V_{\mathrm{O}}^{\bullet\bullet} + 2\mathrm{ZrO}_2.
\end{split}
\end{equation}
Exposure to a humid atmosphere subsequently introduces interstitial protons bonded to lattice oxygen atoms through the hydration reaction,
\begin{equation}
\label{eq:hydration}
\begin{split}
  \mathrm{H}_2\mathrm{O}(\mathrm{g}) + V_{\mathrm{O}}^{\bullet\bullet} + \mathrm{O}_{\mathrm{O}}^{\times}
  \rightleftharpoons 2\mathrm{OH}_{\mathrm{O}}^{\bullet}.
\end{split}
\end{equation}
The resulting proton conductivity, $\sigma_{\mathrm{H}}$, is given by the Nernst--Einstein equation,
\begin{equation}
\label{eq:nernst_einstein}
\begin{split}
  \sigma_{\mathrm{H}} = \frac{F^2C_{\mathrm{H}}D_{\mathrm{H}}}{RT},
\end{split}
\end{equation}
where $F$ is the Faraday constant, $R$ is the gas constant, and $T$ is the absolute temperature, with $C_{\mathrm{H}}$ and $D_{\mathrm{H}}$ denoting the proton concentration and diffusivity, respectively. Under fully hydrated conditions, the proton concentration is equal to the dopant concentration. Thus, dopant solubility determines the maximum proton concentration, making high-concentration doping a potential strategy for enhancing proton conductivity \cite{Tsujikawa2025}. For example, the total proton conductivity of Sc-doped \ce{BaZrO3} has been reported to increase with Sc concentration, reaching approximately 0.01~S~cm$^{-1}$ at around 400~$^\circ$C with 60~mol\% Sc doping \cite{Hyodo2020}. 

Dopant--vacancy association is another important factor affecting proton conductivity in acceptor-doped \ce{BaZrO3}. Oxygen vacancies that allow proton incorporation through hydration can also associate with dopants to form defect complexes, as expressed by
\begin{equation}
\label{eq:dopant_vacancy_association}
\begin{split}
  D_{\mathrm{Zr}}^{\prime} + V_{\mathrm{O}}^{\bullet\bullet} \rightleftharpoons
  (D_{\mathrm{Zr}}^{\prime}-V_{\mathrm{O}}^{\bullet\bullet})^{\bullet}.
\end{split}
\end{equation}
Such association alters the thermodynamic stability of oxygen vacancies and can thereby affect the proton concentration through the hydration equilibrium \cite{Bjorheim2015a,Takahashi2017a,Yamazaki2020}. Furthermore, dopant--vacancy association may influence proton diffusion by affecting dopant distributions and the resulting proton trapping \cite{Kasamatsu2020,Fujii2021}. Therefore, understanding both dopant solubility and dopant--vacancy association is important for improving proton conductivity.

First-principles calculations of defect formation and association energies in the dilute limit have been widely used to investigate dopant solubility and association in acceptor-doped \ce{BaZrO3} \cite{Sundell2006,Jedvik2015,Takahashi2017a,Yamazaki2020,Fujii2023,Fujii2026}. For example, lower dopant solution energies derived from defect formation energies generally correspond to higher experimental solubility limits \cite{Fujii2026}. The dopant dependence of vacancy association has been attributed in part to the relief of dopant-induced lattice distortions upon association \cite{Yamazaki2020,Fujii2026}. However, these first-principles studies have primarily relied on static electronic energies without accounting for lattice-vibrational contributions. This approach therefore may not fully capture the thermodynamics governing dopant incorporation and dopant--vacancy association at typical sintering temperatures as high as 1900~K for acceptor-doped \ce{BaZrO3} \cite{Gilardi2017,Han2018,Hyodo2020}.

Several studies have investigated vibrational contributions to defect thermodynamics in acceptor-doped \ce{BaZrO3} using phonon calculations \cite{Arrigoni2016,Bjorheim2015a,Bjorheim2015b,Bjorheim2016a,Bjorheim2016b,Ghose2019,Lindman2017,Raja2019}. Bjørheim \textit{et al.} indicated that the lattice contraction upon oxygen-vacancy formation partly causes an increase of 1.0~eV in the formation free energy at 1000~K \cite{Bjorheim2015a,Bjorheim2015b}. Lindman \textit{et al.} showed that lattice vibrations associated with dopant-size-dependent chemical expansion substantially reduce the dopant dependence of grain-boundary segregation free energies \cite{Lindman2017}. These findings highlight the importance of vibrational contributions to defect thermodynamics and their close relationship with defect-induced structural changes. Nevertheless, how these contributions vary with association state has not been systematically compared for a range of dopants. A further limitation is that previous phonon calculations have been restricted to the harmonic approximation, despite the importance of anharmonic effects in \ce{BaZrO3} at high temperatures \cite{Zheng2022}. Explicit consideration of anharmonic lattice vibrations is therefore essential for accurately describing defect thermodynamics at temperatures relevant to sintering.

In this study, we systematically investigate the vibrational contributions to defect formation and dopant--vacancy association in Al-, Ga-, Sc-, and Y-doped \ce{BaZrO3}. For each dopant, we calculate the vibrational free energies of isolated defects and dopant--vacancy complexes using the stochastic self-consistent harmonic approximation (SSCHA), which accounts for anharmonic lattice vibrations \cite{monacelli2021}. We then evaluate the vibrational contributions to defect formation and association free energies in the dilute limit, with particular attention to the structural origins of their dopant dependence. Finally, we include static electronic contributions to assess how lattice vibrations affect defect stability at high temperatures and discuss the results in light of experimentally reported trends.

\section{\label{sec:methods}Computational methods}
\subsection{\label{sec:defect}Defect thermodynamics}
The defect formation free energy at temperature $T$, $\Delta_{\mathrm{f}}G(X^q,T)$, is expressed in the dilute limit as follows \cite{Zhang1991,Kumagai2014,Fujii2024}:
\begin{equation}
\label{eq:defect_formation}
\begin{split}
\Delta_{\mathrm{f}}G(X^q,T)
  = {}&G(X^q,T) - G_{\mathrm{perf}}(T) -\sum_i n_i \mu_i(T) \\
  & + q\left(E_{\mathrm{VBM}} + E_{\mathrm{F}}\right) + E_{\mathrm{corr}}(X^q),
\end{split}
\end{equation}
where $X^q$ denotes defect species $X$ in charge state $q$, $G(X^q, T)$ and $G_\mathrm{perf}(T)$ are the Gibbs free energies of the supercell containing $X^q$ and the perfect supercell, respectively, $n_i$ is the change in the number of atoms of element $i$ in the supercell upon defect formation, and $\mu_i(T)$ is the chemical potential of element $i$. $E_{\mathrm{VBM}}$ is the energy of the valence-band maximum (VBM) of the perfect crystal, $E_{\mathrm{F}}$ is the Fermi level referenced to $E_{\mathrm{VBM}}$, and $E_{\mathrm{corr}}(X^q)$ is the finite-size correction for charged-defect supercell calculations under periodic boundary conditions. The Gibbs free energy was approximated as $G(T) \simeq E^{\mathrm{el}} + F^{\mathrm{vib}}(T)$, where the static electronic energy $E^{\mathrm{el}}$ and lattice-vibrational free energy $F^{\mathrm{vib}}(T)$ were evaluated for the relaxed structures of the defect-containing and perfect supercells with volumes $V$ and $V_{\mathrm{perf}}$, respectively. Structural relaxations and evaluations of $E^{\mathrm{el}}$, $E_{\mathrm{corr}}(X^q)$, and the static electronic contributions to $\mu_i$ were performed using density functional theory (DFT) calculations with VASP \cite{Kresse1993-ky,Kresse1996-dr,Kresse1996-gu,Kresse1999-pq} and PYDEFECT \cite{Kumagai2014,Kumagai2021} (see the SI Section~S1 for details).

The vibrational contribution to the defect formation free energy at temperature $T$, $\Delta_{\mathrm f}F^{\mathrm{vib}}(X^q,T)$, was evaluated by
\begin{equation}
\label{eq:vib_defect_formation}
\Delta_{\mathrm f}F^{\mathrm{vib}}(X^q,T)
  = F^{\mathrm{vib}}(X^q,T)
  - F_{\mathrm{perf}}^{\mathrm{vib}}(T)
  - \sum_i n_i \mu_i^{\mathrm{th}}(T),
\end{equation}
where $\mu_i^{\mathrm{th}}(T)$ is the temperature-dependent contribution to the chemical potential of element $i$.
The chemical potentials $\mu_{\ce{Ba}}(T)$, $\mu_{\ce{Zr}}(T)$, and $\mu_D(T)$ ($D =$ Al, Ga, Sc, and Y) were determined at each temperature by solving the following equations for thermal equilibrium among \ce{BaZrO3}, \ce{Ba3Zr2O7}, and \ce{Ba$D$2O4}:
\begin{equation}
\begin{aligned}
\label{eq:equilibrium_condition}
g_{\ce{BaZrO3}}(T)
  & = \mu_{\ce{Ba}}(T) + \mu_{\ce{Zr}}(T) + 3\mu_{\mathrm{O}}(T), \\
g_{\ce{Ba3Zr2O7}}(T)
  & = 3\mu_{\ce{Ba}}(T) + 2\mu_{\ce{Zr}}(T) + 7\mu_{\mathrm{O}}(T), \\
g_{\ce{Ba$D$2O4}}(T)
  & = \mu_{\ce{Ba}}(T) + 2\mu_D(T) + 4\mu_{\mathrm{O}}(T),
\end{aligned}
\end{equation}
where $g_\alpha(T)$ denotes the Gibbs free energy per formula unit of solid phase $\alpha$. These reference phases were selected from known Ba-containing oxides, with \ce{Ba3Zr2O7} defining a Ba-rich reference condition and \ce{Ba$D$2O4} providing a consistent basis for comparing the dopants \cite{Dash1994,Gong2007,Kimura1982,Kahlenberg2000,Kwestroo1974,Kale1989}. Here, the oxygen chemical potential $\mu_{\mathrm{O}}(T)$ at temperature $T$ and the standard-state pressure ($p^\circ=1$~bar) was evaluated as
\begin{equation}
\label{eq:oxygen_chemical_potential}
\mu_{\mathrm{O}}(T)
 = \frac{1}{2}\left[
 H_{\ce{O2}}(0,p^\circ)
 + \Delta H_{\ce{O2}}(T,p^\circ)
 - T S_{\ce{O2}}(T,p^\circ)
 \right],
\end{equation}
where $H_{\ce{O2}}(0,p^\circ)$ is the enthalpy of \ce{O2} gas at 0~K and $p^\circ$, which was approximated by the total energy of an isolated oxygen dimer obtained from DFT calculations using a sufficiently large supercell \cite{Fujii2024}. $\Delta H_{\ce{O2}}(T,p^\circ)$ is the change in enthalpy from 0~K to $T$, and $S_{\ce{O2}}(T,p^\circ)$ is the entropy at $T$ and $p^\circ$. The values of $\Delta H_{\ce{O2}}(T,p^\circ)$ and $S_{\ce{O2}}(T,p^\circ)$ were taken from the NIST--JANAF thermochemical tables \cite{chase1998}. The temperature-dependent contributions to the chemical potentials, $\mu_i^{\mathrm{th}}(T)$, were obtained from these equilibrium relations using the vibrational free energies for the solid phases and $\Delta H_{\ce{O2}}(T,p^\circ)-T S_{\ce{O2}}(T,p^\circ)$ for the \ce{O2} gas phase.

\subsection{\label{sec:defect_model}Defect models and association reactions}
\begin{figure}[t]
\centering
\includegraphics[width=0.80\linewidth]{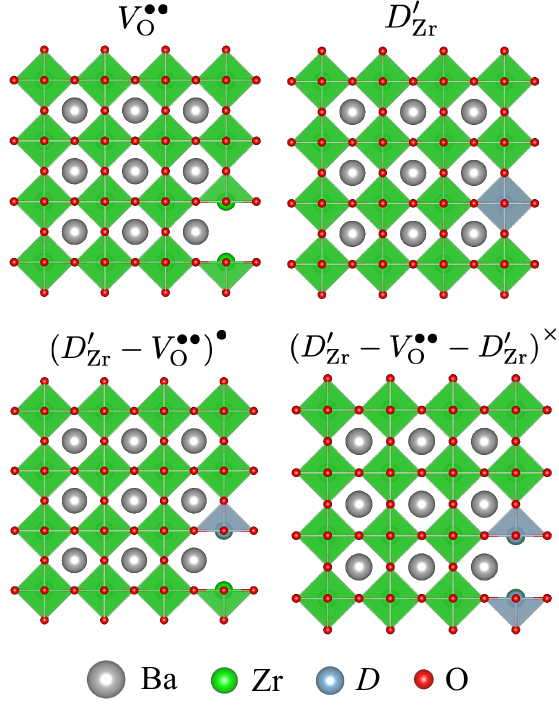}
\caption{
\label{fig:defect_model}
Schematic representations of the defect models in \ce{BaZrO3}: an isolated oxygen vacancy ($V_{\mathrm O}^{\bullet\bullet}$), an isolated substitutional dopant ($D_{\mathrm{Zr}}^{\prime}$), a dopant–vacancy complex ($(D_{\mathrm{Zr}}^{\prime}-V_{\mathrm O}^{\bullet\bullet})^{\bullet}$), and a dopant–vacancy–dopant complex ($(D_{\mathrm{Zr}}^{\prime}-V_{\mathrm O}^{\bullet\bullet}-D_{\mathrm{Zr}}^{\prime})^{\times}$), where $D=\mathrm{Al}, \mathrm{Ga}, \mathrm{Sc}, \mathrm{Y}$. 
}
\end{figure}

Defect models were constructed using a $4\times4\times4$ cubic \ce{BaZrO3} supercell containing 320 atoms by introducing an oxygen vacancy $V_{\mathrm O}^{\bullet\bullet}$, a substitutional acceptor dopant $D_{\mathrm{Zr}}^{\prime}$, or the defect complexes $(D_{\mathrm{Zr}}^{\prime}-V_{\mathrm O}^{\bullet\bullet})^{\bullet}$ and $(D_{\mathrm{Zr}}^{\prime}-V_{\mathrm O}^{\bullet\bullet}-D_{\mathrm{Zr}}^{\prime})^{\times}$, as shown in Fig.~\ref{fig:defect_model}.
Based on these defect models, we considered three charge-neutral association states involving two dopants and one oxygen vacancy: the separated state ($S$: $D_{\mathrm{Zr}}^{\prime}+V_{\mathrm{O}}^{\bullet\bullet}+D_{\mathrm{Zr}}^{\prime}$), the partially associated state ($P$: $(D_{\mathrm{Zr}}^{\prime}-V_{\mathrm{O}}^{\bullet\bullet})^{\bullet}+D_{\mathrm{Zr}}^{\prime}$), and the fully associated state ($A$: $(D_{\mathrm{Zr}}^{\prime}-V_{\mathrm{O}}^{\bullet\bullet}-D_{\mathrm{Zr}}^{\prime})^{\times}$).
For each state, the total defect formation free energy, $\Delta_{\mathrm{f}}G_{\mathrm{tot}}(T)$, which also serves as a measure of the thermodynamic favorability of dopant incorporation, was evaluated by summing the $\Delta_{\mathrm{f}}G$ of its constituent defects:
\begin{equation}
\label{eq:total_defect_formation}
\begin{aligned}
 \Delta_{\mathrm{f}}G_{\mathrm{tot}}^{S}(T)
  = {}&  2\Delta_{\mathrm{f}}G(D_{\mathrm{Zr}}^{\prime},T)
       + \Delta_{\mathrm{f}}G(V_{\mathrm{O}}^{\bullet\bullet},T), \\
\Delta_{\mathrm{f}}G_{\mathrm{tot}}^{P}(T)
  = {}&   \Delta_{\mathrm{f}}G((D_{\mathrm{Zr}}^{\prime} - V_{\mathrm{O}}^{\bullet\bullet})^{\bullet},T) + \Delta_{\mathrm{f}}G(D_{\mathrm{Zr}}^{\prime},T),\\
\Delta_{\mathrm{f}}G_{\mathrm{tot}}^{A}(T)
  = {}&   \Delta_{\mathrm{f}}G((D_{\mathrm{Zr}}^{\prime}-V_{\mathrm{O}}^{\bullet\bullet}-D_{\mathrm{Zr}}^{\prime})^{\times},T).
\end{aligned}
\end{equation}
Because each state is charge neutral, the Fermi-level-dependent terms $q\left(E_{\mathrm{VBM}} + E_{\mathrm{F}}\right)$ in Eq.~(\ref{eq:defect_formation}) do not contribute to $\Delta_{\mathrm{f}}G_{\mathrm{tot}}(T)$. The corresponding total vibrational contributions, $\Delta_{\mathrm{f}}F_{\mathrm{tot}}^{\mathrm{vib}}(T)$, were evaluated using the same summation expressions.

To evaluate the relative stability of these states, we considered the association reactions $S\rightarrow P$, $P\rightarrow A$, and $S\rightarrow A$, and calculated their association free energies, $G_{\mathrm{as}}(T)$, as the differences between the $\Delta_{\mathrm{f}}G_{\mathrm{tot}}(T)$ of the final and initial states:
\begin{equation}
\label{eq:association_free_energy}
\begin{aligned}
 G_{\mathrm{as}}^{S\rightarrow P}(T)
  = {}& \Delta_{\mathrm{f}}G_{\mathrm{tot}}^{P}(T) - \Delta_{\mathrm{f}}G_{\mathrm{tot}}^{S}(T), \\
        G_{\mathrm{as}}^{P\rightarrow A}(T)
  ={}&  \Delta_{\mathrm{f}}G_{\mathrm{tot}}^{A}(T) - \Delta_{\mathrm{f}}G_{\mathrm{tot}}^{P}(T), \\
        G_{\mathrm{as}}^{S\rightarrow A}(T)
  ={}&  \Delta_{\mathrm{f}}G_{\mathrm{tot}}^{A}(T) - \Delta_{\mathrm{f}}G_{\mathrm{tot}}^{S}(T).
\end{aligned}
\end{equation}
The corresponding vibrational contributions, $F_{\mathrm{as}}^{\mathrm{vib}}(T)$, were obtained from the differences in $\Delta_{\mathrm{f}}F_{\mathrm{tot}}^{\mathrm{vib}}(T)$.

\subsection{\label{sec:phonon}Anharmonic phonon calculations}
To account for lattice anharmonicity in the vibrational free energy, we performed stochastic self-consistent harmonic approximation (SSCHA) calculations \cite{monacelli2021,togo2022}. In the SSCHA, the vibrational free energy, $F^{\mathrm{vib}}$, at each temperature $T$ was evaluated as
\begin{equation}
\label{eq:sscha_free_energy}
F^{\mathrm{vib}}(T)
 = F_{H_{\mathrm{eff}}}^{\mathrm{vib}}(T)
 + \left\langle \Delta U-\mathcal{U} \right\rangle_{\rho_{H_{\mathrm{eff}}}(T)},
\end{equation}
where $F_{H_{\mathrm{eff}}}^{\mathrm{vib}}(T)$ is the vibrational free energy of the effective harmonic Hamiltonian $H_{\mathrm{eff}}$, and $\langle\cdots\rangle_{\rho_{H_{\mathrm{eff}}}(T)}$ denotes an ensemble average over its density matrix $\rho_{H_{\mathrm{eff}}}(T)$. $\mathcal{U}$ is the harmonic potential energy, whereas $\Delta U$ is the potential-energy change caused by the atomic displacement $u$ from the reference centroid structure. $u$ were sampled from $\rho_{H_{\mathrm{eff}}}(T)$, which is defined by the effective force constants $\Phi_{\mathrm{eff}}$ at temperature $T$. $F_{H_{\mathrm{eff}}}^{\mathrm{vib}}(T)$ was evaluated using the harmonic expression
\begin{equation}
\label{eq:harmonic_free_energy}
F_{H_{\mathrm{eff}}}^{\mathrm{vib}}(T)
 = \sum_{q\nu} \left[
 \frac{\hbar\Omega_{q\nu}(T)}{2}
 + k_{\mathrm B}T \ln \left\{
 1-\exp\left(-\frac{\hbar\Omega_{q\nu}(T)}{k_{\mathrm B}T}\right)
 \right\}
 \right],
\end{equation}
where $k_{\mathrm B}$ is the Boltzmann constant, $\hbar$ is the reduced Planck constant, and $\Omega_{q\nu}(T)$ is the renormalized phonon frequency of mode $\nu$ at wave vector $q$. $\Omega_{q\nu}(T)$ were obtained by diagonalizing the dynamical matrices constructed from $\Phi_{\mathrm{eff}}$ at temperature $T$. Similarly, the vibrational entropy, $S^{\mathrm{vib}}(T)$, was evaluated from $\Omega_{q\nu}(T)$ as
\begin{equation}
\label{eq:harmonic_entropy}
\begin{split}
S^{\mathrm{vib}}(T)
 = {}& \frac{1}{2T}\sum_{q\nu}\hbar\Omega_{q\nu}(T)
 \coth\left(\frac{\hbar\Omega_{q\nu}(T)}{2k_{\mathrm B}T}\right) \\
 & - k_{\mathrm B}\sum_{q\nu}\ln\left[
 2\sinh\left(\frac{\hbar\Omega_{q\nu}(T)}{2k_{\mathrm B}T}\right)
 \right].
\end{split}
\end{equation}
SSCHA calculations were performed at temperatures from 0 to 2000~K in 100~K increments. Further details of the SSCHA procedure are provided in SI Section~S2.

\subsection{\label{sec:mlp}Construction of machine-learning potentials}
Each SSCHA iteration requires the evaluation of potential energies and atomic forces for 10,000 displaced supercell configurations. To accelerate these evaluations, we therefore used machine-learning potentials (MLPs) based on SevenNet \cite{Yutack2024} constructed by fine-tuning the pretrained SevenNet-omat model. For each structural model, a training dataset of 1,000 configurations was generated by sampling atomic displacements from the harmonic density matrix $\rho_H$ associated with the corresponding harmonic force constants. Each dataset comprised 250 configurations sampled at 500, 1000, 1500, and 2000~K. Using these datasets, each MLP was trained for 50 epochs with a batch size of 4, while retaining the original model architecture. The Huber loss function was employed with equal weights of 1.0 for the energy and atomic-force terms, and the model parameters were optimized using the AdamW optimizer with a learning rate of $5.0 \times 10^{-4}$ and a weight decay of $1.0 \times 10^{-3}$. 

For each MLP, predictive accuracy was evaluated against DFT using 200 test configurations sampled from the SSCHA calculations at 2000~K. Figures~S1 and S2 show parity plots comparing the DFT and MLP predictions of the energies and atomic forces. The corresponding root-mean-square errors (RMSEs), together with the absolute error in the ensemble-averaged potential-energy change $\langle\Delta U\rangle_{\rho_{H_{\mathrm{eff}}}}$ in Eq.~(\ref{eq:sscha_free_energy}), are summarized in Table~\ref{tab:mlp_accuracy}. The energy and force RMSEs were below 0.22~meV/atom and 0.020~eV/\AA, respectively, while the absolute error in $\langle\Delta U\rangle_{\rho_{H_{\mathrm{eff}}}}$ was below 0.20~meV/atom. These results indicate that the MLPs accurately reproduce the potential-energy surface over the configurational space sampled in the SSCHA calculations.
\begin{table}[t]
\centering
\caption{
\label{tab:mlp_accuracy}
Predictive accuracy of the MLPs for perfect and defective \ce{BaZrO3} models as well as the reference phases, evaluated using RMSEs in energies and atomic forces, together with the absolute error in the ensemble-averaged potential-energy change, $\langle\Delta U\rangle$.
}
\small
{\renewcommand{\arraystretch}{1.15}
\begin{tabular*}{\columnwidth}{@{\extracolsep{\fill}}lccc@{}}
\toprule
\multirow{2}{*}{Structural model}
& RMSE$_{\mathrm{energy}}$
& RMSE$_{\mathrm{force}}$
& $|\langle \Delta U_{\mathrm{DFT}}\rangle - \langle \Delta U_{\mathrm{MLP}}\rangle|$ \\
& [meV/atom]
& [eV/\AA]
& [meV/atom] \\
\midrule

Perfect
& 0.0818 & 0.0126 & 0.0495 \\

$V_{\mathrm{O}}^{\bullet\bullet}$
& 0.0956 & 0.0136 & 0.0198 \\

$\mathrm{Al}_{\mathrm{Zr}}^{\prime}$
& 0.0864 & 0.0130 & 0.0312 \\

$(\mathrm{Al}_{\mathrm{Zr}}^{\prime}
-V_{\mathrm{O}}^{\bullet\bullet})^{\bullet}$
& 0.1409 & 0.0136 & 0.0192 \\

$(\mathrm{Al}_{\mathrm{Zr}}^{\prime}
-V_{\mathrm{O}}^{\bullet\bullet}
-\mathrm{Al}_{\mathrm{Zr}}^{\prime})^{\times}$
& 0.1416 & 0.0128 & 0.0588 \\

$\mathrm{Ga}_{\mathrm{Zr}}^{\prime}$
& 0.0870 & 0.0123 & 0.0280 \\

$(\mathrm{Ga}_{\mathrm{Zr}}^{\prime}
-V_{\mathrm{O}}^{\bullet\bullet})^{\bullet}$
& 0.1113 & 0.0132 & 0.0081 \\

$(\mathrm{Ga}_{\mathrm{Zr}}^{\prime}
-V_{\mathrm{O}}^{\bullet\bullet}
-\mathrm{Ga}_{\mathrm{Zr}}^{\prime})^{\times}$
& 0.0920 & 0.0132 & 0.0234 \\

$\mathrm{Sc}_{\mathrm{Zr}}^{\prime}$
& 0.1533 & 0.0129 & 0.1902 \\

$(\mathrm{Sc}_{\mathrm{Zr}}^{\prime}
-V_{\mathrm{O}}^{\bullet\bullet})^{\bullet}$
& 0.0930 & 0.0136 & 0.0049 \\

$(\mathrm{Sc}_{\mathrm{Zr}}^{\prime}
-V_{\mathrm{O}}^{\bullet\bullet}
-\mathrm{Sc}_{\mathrm{Zr}}^{\prime})^{\times}$
& 0.0867 & 0.0127 & 0.0698 \\

$\mathrm{Y}_{\mathrm{Zr}}^{\prime}$
& 0.1084 & 0.0130 & 0.0785 \\

$(\mathrm{Y}_{\mathrm{Zr}}^{\prime}
-V_{\mathrm{O}}^{\bullet\bullet})^{\bullet}$
& 0.0947 & 0.0133 & 0.0640 \\

$(\mathrm{Y}_{\mathrm{Zr}}^{\prime}
-V_{\mathrm{O}}^{\bullet\bullet}
-\mathrm{Y}_{\mathrm{Zr}}^{\prime})^{\times}$
& 0.1442 & 0.0145 & 0.1839 \\

$\mathrm{BaAl_2O_4}$
& 0.1209 & 0.0110 & 0.0258 \\

$\mathrm{BaGa_2O_4}$
& 0.1667 & 0.0130 & 0.0644 \\

$\mathrm{BaSc_2O_4}$
& 0.1630 & 0.0190 & 0.1183 \\

$\mathrm{BaY_2O_4}$
& 0.2157 & 0.0143 & 0.0384 \\

$\mathrm{Ba_3Zr_2O_7}$
& 0.1989 & 0.0156 & 0.0669 \\

\bottomrule
\end{tabular*}
}

\end{table}

\section{\label{sec:results}Results and discussion}
\subsection{\label{sec:dopant}Vibrational contributions to defect formation}
\begin{figure}[t]
\centering
\includegraphics[width=\linewidth]{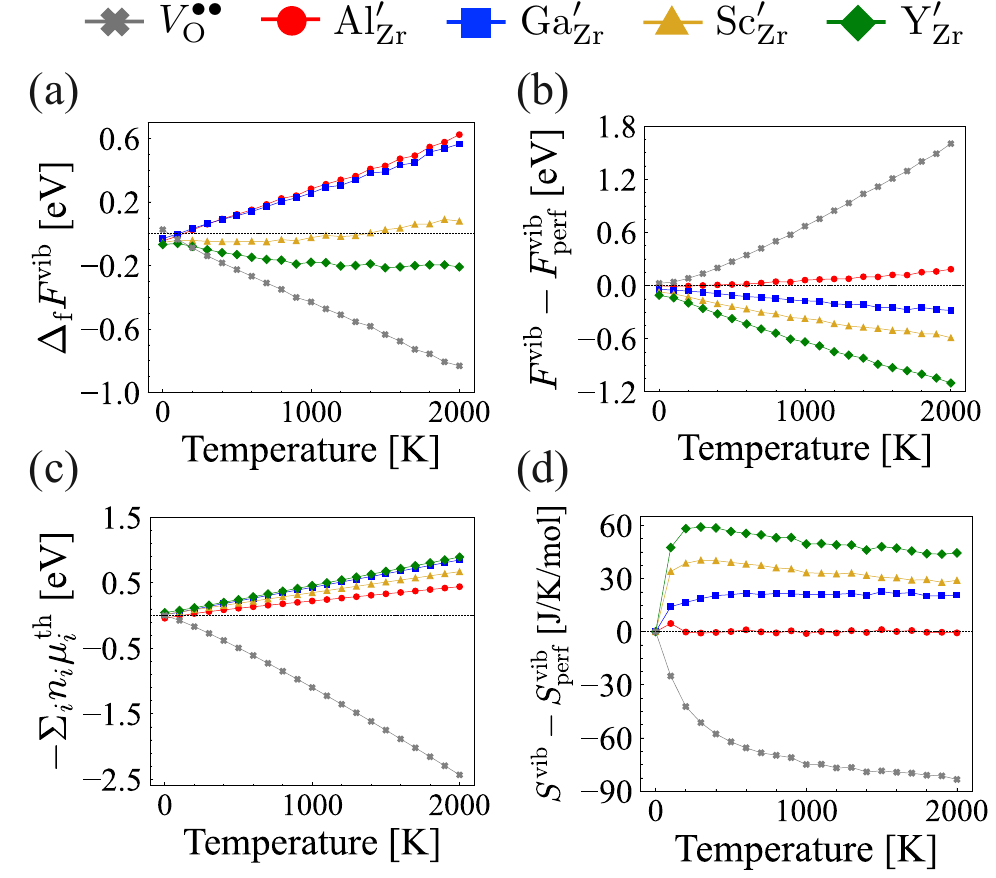}
\caption{
\label{fig:dopant_fe}
(a) Vibrational contributions to the defect formation free energy, $\Delta_{\mathrm{f}}F^{\mathrm{vib}}$, (b) excess vibrational free energy, $F^{\mathrm{vib}}-F_{\mathrm{perf}}^{\mathrm{vib}}$, (c) thermal chemical-potential contribution, $-\sum_i n_i\mu_i^{\mathrm{th}}$, and (d) excess vibrational entropy, $S^{\mathrm{vib}}-S_{\mathrm{perf}}^{\mathrm{vib}}$, as functions of temperature for isolated point defects ($V_{\mathrm{O}}^{\bullet\bullet}$ and $D_{\mathrm{Zr}}^{\prime}$) in \ce{BaZrO3}, where $D=$ Al, Ga, Sc, Y. Red circles, blue squares, yellow triangles, and green diamonds represent Al, Ga, Sc, and Y, respectively, while gray crosses represent $V_{\mathrm{O}}^{\bullet\bullet}$.
}
\end{figure}

Figure~\ref{fig:dopant_fe} shows the temperature dependence of $\Delta_{\mathrm{f}}F^{\mathrm{vib}}$, the excess vibrational free energy, $F^{\mathrm{vib}}-F_{\mathrm{perf}}^{\mathrm{vib}}$, the thermal chemical-potential contribution to $\Delta_{\mathrm{f}}F^{\mathrm{vib}}$, $-\sum_i n_i\mu_i^{\mathrm{th}}$, and the excess vibrational entropy, $S^{\mathrm{vib}}-S_{\mathrm{perf}}^{\mathrm{vib}}$, for the isolated point defects ($V_{\mathrm{O}}^{\bullet\bullet}$ and $D_{\mathrm{Zr}}^{\prime}$). According to Eq.~(\ref{eq:vib_defect_formation}), $\Delta_{\mathrm{f}}F^{\mathrm{vib}}$ shown in Fig.~\ref{fig:dopant_fe}(a) is the sum of the two contributions ($F^{\mathrm{vib}}-F_{\mathrm{perf}}^{\mathrm{vib}}$ and $-\sum_i n_i\mu_i^{\mathrm{th}}$) shown in Figs.~\ref{fig:dopant_fe}(b) and (c), respectively. Here, changes in the cell volume upon defect formation are taken into account.

For $V_{\mathrm{O}}^{\bullet\bullet}$, $\Delta_{\mathrm{f}}F^{\mathrm{vib}}$ decreases with increasing temperature, reaching approximately $-0.8$~eV at 1900~K (Fig.~\ref{fig:dopant_fe}(a)). This indicates that the vibrational contribution substantially stabilizes oxygen vacancies at high temperatures. $V_{\mathrm{O}}^{\bullet\bullet}$ exhibits a large positive excess vibrational free energy (Fig.~\ref{fig:dopant_fe}(b)) and a large negative excess vibrational entropy (Fig.~\ref{fig:dopant_fe}(d)). This probably reflects both the reduction in vibrational degrees of freedom upon removal of an oxygen atom and phonon hardening associated with lattice contraction \cite{Bjorheim2015a}. On the other hand, the thermal chemical-potential contribution is strongly negative (Fig.~\ref{fig:dopant_fe}(c)), due to the decrease in $\mu_{\mathrm{O}}$ with increasing temperature. This decrease is driven by the high entropy of gaseous \ce{O2}, particularly its translational and rotational contributions. The negative thermal chemical-potential contribution outweighs the positive excess vibrational free energy, resulting in a negative $\Delta_{\mathrm{f}}F^{\mathrm{vib}}$ for $V_{\mathrm{O}}^{\bullet\bullet}$.

For $D_{\mathrm{Zr}}^{\prime}$, $\Delta_{\mathrm{f}}F^{\mathrm{vib}}$ increases with temperature at similar rates for Al and Ga, rises more slowly for Sc, and decreases slightly for Y (Fig.~\ref{fig:dopant_fe}(a)). The differences among the dopants become more pronounced at higher temperatures, with $\Delta_{\mathrm{f}}F^{\mathrm{vib}}$ generally decreasing in the order $\mathrm{Al}\geq\mathrm{Ga}>\mathrm{Sc}>\mathrm{Y}$. This indicates that the vibrational contribution becomes more favorable with increasing dopant ionic radius [\ce{Al^3+} (0.535~\AA) < \ce{Ga^3+} (0.620~\AA) < \ce{Zr^4+} (0.720~\AA) < \ce{Sc^3+} (0.745~\AA) < \ce{Y^3+} (0.900~\AA)] \cite{Shannon1976}. At 1900~K, the vibrational contribution destabilizes Al and Ga dopants by approximately 0.6~eV, has a little effect on the stability of Sc dopants, and stabilizes Y dopants by approximately 0.2~eV. A similar trend is also observed for the dopant--vacancy complexes $(D_{\mathrm{Zr}}^{\prime}-V_{\mathrm{O}}^{\bullet\bullet})^{\bullet}$ and $(D_{\mathrm{Zr}}^{\prime}-V_{\mathrm{O}}^{\bullet\bullet}-D_{\mathrm{Zr}}^{\prime})^{\times}$ (Fig.~S3), and their behavior is discussed later in terms of defect association.

This systematic dopant dependence is even more evident in the excess vibrational free energy, which decreases with increasing dopant ionic radius (Fig.~\ref{fig:dopant_fe}(b)). It remains relatively small for Al at high temperatures and becomes progressively more negative from Ga to Y. The excess vibrational entropy increases in the same order (Fig.~\ref{fig:dopant_fe}(d)), consistent with the decrease in excess vibrational free energy through the $-TS$ term. This dependence on dopant ionic radius is consistent with previous findings for substitutional dopants \cite{Lindman2017} and suggests that dopant-size-dependent structural changes may influence vibrational entropy. In contrast, the thermal chemical-potential contribution does not follow this order (Fig.~\ref{fig:dopant_fe}(c)), with its dopant dependence reflecting differences in the vibrational free energies of the competing \ce{Ba$D$2O4} phases defined by Eq.~(\ref{eq:equilibrium_condition}). The differences in excess vibrational free energy among dopants are larger than those in the thermal chemical-potential contribution and thus primarily govern the dopant dependence of $\Delta_{\mathrm{f}}F^{\mathrm{vib}}$ (Fig.~\ref{fig:dopant_fe}(a)).

\begin{figure}[t]
\centering
\includegraphics[width=\linewidth]{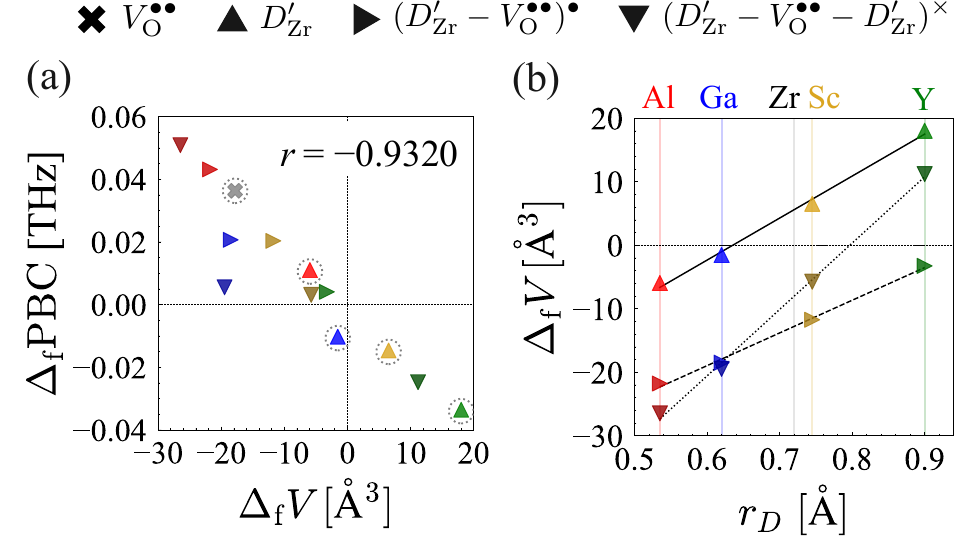}
\caption{
\label{fig:pbc_volume_radius}
(a) Relationship between phonon band-center (PBC) shifts, $\Delta_{\mathrm{f}}\mathrm{PBC} = \mathrm{PBC}-\mathrm{PBC}_{\mathrm{perf}}$, evaluated at 1900~K, and excess volume, $\Delta_{\mathrm{f}}V = V-V_{\mathrm{perf}}$, both relative to perfect \ce{BaZrO3}. (b) Excess volume as a function of dopant ionic radius, $r_D$. Upward, rightward, and downward triangles denote $D_{\mathrm{Zr}}^{\prime}$, $(D_{\mathrm{Zr}}^{\prime}-V_{\mathrm{O}}^{\bullet\bullet})^{\bullet}$, and $(D_{\mathrm{Zr}}^{\prime}-V_{\mathrm{O}}^{\bullet\bullet}-D_{\mathrm{Zr}}^{\prime})^{\times}$, respectively, where $D=$ Al, Ga, Sc, Y. In (a), gray crosses represent the isolated oxygen vacancy $V_{\mathrm{O}}^{\bullet\bullet}$, and dotted outlines highlight the isolated point defects ($V_{\mathrm{O}}^{\bullet\bullet}$ and $D_{\mathrm{Zr}}^{\prime}$). In (b), solid, dashed, and dotted lines represent linear fits to the data for these three defect configurations, with slopes of $66.1$, $51.5$, and $104.5$~\AA$^2$, respectively. The shaded vertical lines indicate the ionic radii of Al, Ga, Zr, Sc, and Y. Red, blue, yellow, and green symbols represent Al, Ga, Sc, and Y, respectively.
}
\end{figure}

In the high-temperature limit, Eq.~(\ref{eq:harmonic_entropy}) gives $S^{\mathrm{vib}}(T)\simeq k_{\mathrm B}\sum_{q\nu}[1-\ln(\hbar\Omega_{q\nu}(T)/k_{\mathrm B}T)]$, indicating that lower phonon frequencies lead to higher vibrational entropy and hence lower excess vibrational free energy. We therefore examined how phonon frequencies vary with lattice volume, in light of previous calculations linking lattice contraction upon oxygen-vacancy formation to phonon hardening \cite{Bjorheim2015a}. To characterize phonon-frequency shifts, we used the phonon band center (PBC), which represents the mean phonon frequency weighted by the phonon density of states. Figure~\ref{fig:pbc_volume_radius}(a) shows the relationship between the PBC shift, $\Delta_{\mathrm{f}}\mathrm{PBC} = \mathrm{PBC}-\mathrm{PBC}_{\mathrm{perf}}$, and the excess volume, $\Delta_{\mathrm{f}}V = V-V_{\mathrm{perf}}$, both relative to perfect \ce{BaZrO3}. The PBCs were evaluated at 1900~K, assuming a typical sintering temperature.
A strong negative correlation is observed between the PBC shift and excess volume (Pearson correlation coefficient $r=-0.9320$), indicating that phonon frequencies decrease on average with increasing lattice volume. This trend can be attributed to the increase in bond lengths upon lattice expansion, which can reduce the effective force constants and lead to phonon softening. This correlation is also evident for the dopant--vacancy complexes: for a given dopant, the isolated dopant defect generally exhibits a larger excess volume and a lower PBC shift than the corresponding complexes. These results suggest that excess volume serves as a common descriptor of average phonon-frequency shifts across different dopants and defect configurations. A slight deviation from this correlation is observed for Ga and may be related to the relatively small Ga--O bond force constants (Fig.~S7(a)), although the exact reason remains unclear.

Similar negative correlations with excess volume are also observed for the element-resolved PBC shifts of Ba, Zr, and O (Fig.~S4). Furthermore, an analysis of polyhedral volumes reveals changes consistent with the excess-volume trend not only in the dopant-centered $D$O$_6$ octahedra but also in the \ce{BaO12} and \ce{ZrO6} polyhedra of the host lattice, although the magnitude of the volume changes varies substantially among the polyhedra (Fig.~S5). These results suggest that phonon softening and hardening associated with lattice-volume changes are not limited to local vibrations around dopants but also involve changes in the vibrational states of the \ce{BaZrO3} host lattice.

Figure~\ref{fig:pbc_volume_radius}(b) shows the excess volume as a function of dopant ionic radius \cite{Shannon1976}. A clear positive correlation is observed for the isolated dopant defect and both dopant--vacancy complexes, with the excess volume increasing systematically as the ionic radius increases. This correlation indicates that local structural changes associated with dopant size are reflected in the overall lattice contraction or expansion regardless of defect type. Together with the negative correlation between the PBC shift and excess volume, these results suggest that dopant-size-dependent lattice-volume changes are an important factor governing $\Delta_{\mathrm{f}}F^{\mathrm{vib}}$ through phonon softening or hardening. Furthermore, the slope of excess volume versus ionic radius for the two-dopant complex $(D_{\mathrm{Zr}}^{\prime}-V_{\mathrm{O}}^{\bullet\bullet}-D_{\mathrm{Zr}}^{\prime})^{\times}$ is approximately twice that for the one-dopant complex $(D_{\mathrm{Zr}}^{\prime}-V_{\mathrm{O}}^{\bullet\bullet})^{\bullet}$, indicating that the dopant-size dependence of excess volume is approximately additive with respect to the number of dopants.

\begin{figure}[t]
\centering
\includegraphics[width=\linewidth]{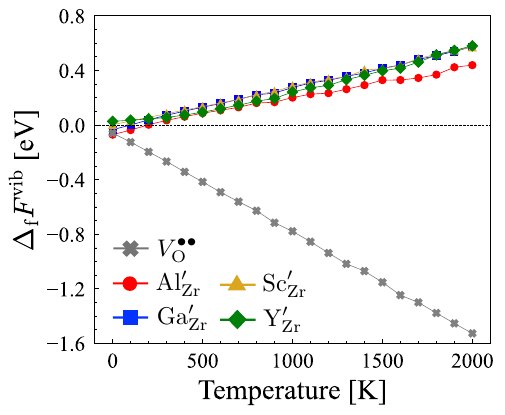}
\caption{
\label{fig:dopant_fe_fixed_cell}
Vibrational contributions to the defect formation free energy, $\Delta_{\mathrm{f}}F^{\mathrm{vib}}$, calculated using structures relaxed only with respect to atomic positions while keeping the lattice parameters fixed. The results are shown as functions of temperature for isolated point defects ($D_{\mathrm{Zr}}^{\prime}$ and $V_{\mathrm{O}}^{\bullet\bullet}$) in \ce{BaZrO3}, where $D=$ Al, Ga, Sc, Y. Red circles, blue squares, yellow triangles, and green diamonds represent Al, Ga, Sc, and Y, respectively, while gray crosses represent $V_{\mathrm{O}}^{\bullet\bullet}$.
}
\end{figure}

We also calculated $\Delta_{\mathrm{f}}F^{\mathrm{vib}}$ for structures in which the lattice parameters were kept unchanged upon defect formation, to directly examine the effect of lattice-volume changes on $\Delta_{\mathrm{f}}F^{\mathrm{vib}}$. Figures~\ref{fig:dopant_fe_fixed_cell} and S6 show the results for the isolated point defects and the two dopant--vacancy complexes, respectively.
With the lattice parameters fixed, the differences in $\Delta_{\mathrm{f}}F^{\mathrm{vib}}$ among dopants are substantially reduced, and the systematic dopant dependence observed in Figs.~\ref{fig:dopant_fe} and S3 becomes much less evident.
These results further support that lattice-volume changes are a major factor governing the dopant dependence of $\Delta_{\mathrm{f}}F^{\mathrm{vib}}$. Furthermore, fixing the lattice parameters decreases $\Delta_{\mathrm{f}}F^{\mathrm{vib}}$ for $V_{\mathrm{O}}^{\bullet\bullet}$ from approximately $-0.8$ to $-1.5$~eV at 1900~K, indicating that lattice contraction upon oxygen-vacancy formation suppresses the vibrational stabilization of oxygen vacancies.

\begin{figure}[t]
\centering
\includegraphics[width=\linewidth]{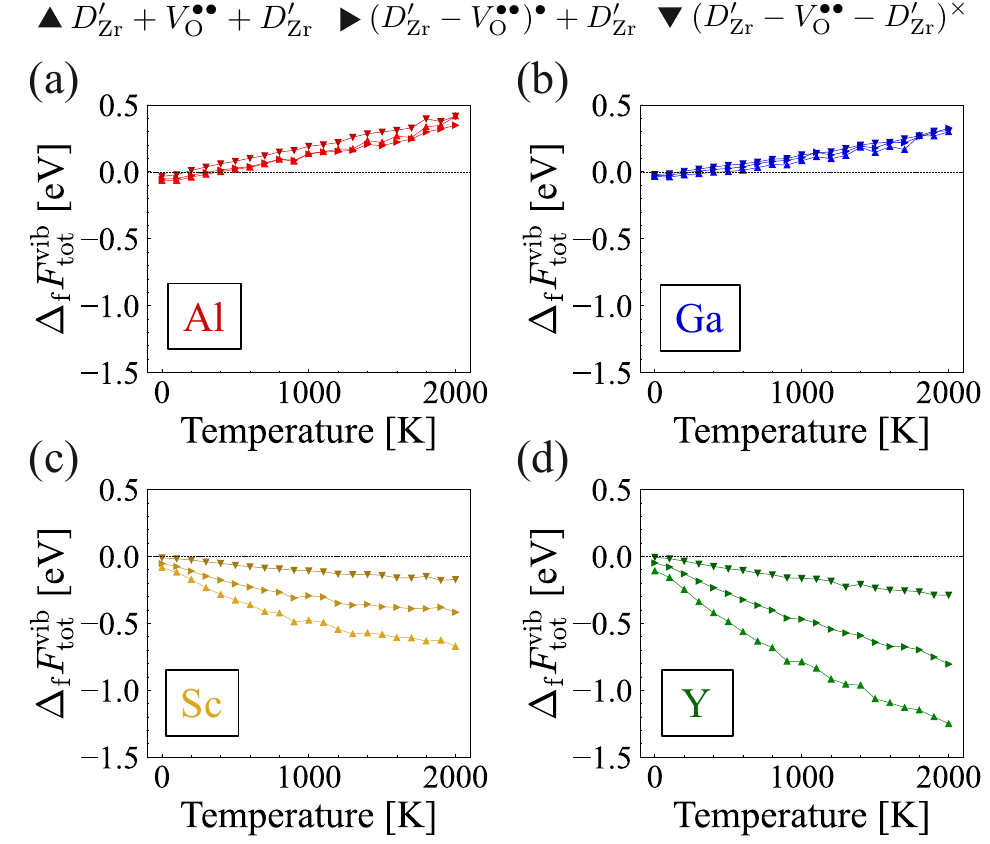}
\caption{
\label{fig:total_defect_fe_vib}
Vibrational contributions to the total defect formation free energy, $\Delta_{\mathrm{f}}F_{\mathrm{tot}}^{\mathrm{vib}}$, as a function of temperature for three association states of two dopants and one oxygen vacancy in (a) Al-, (b) Ga-, (c) Sc-, and (d) Y-doped \ce{BaZrO3}. Upward, rightward, and downward triangles denote the separated ($S: D_{\mathrm{Zr}}^{\prime}+V_{\mathrm{O}}^{\bullet\bullet}+D_{\mathrm{Zr}}^{\prime}$), partially associated ($P: (D_{\mathrm{Zr}}^{\prime}-V_{\mathrm{O}}^{\bullet\bullet})^{\bullet}+D_{\mathrm{Zr}}^{\prime}$), and fully associated ($A: (D_{\mathrm{Zr}}^{\prime}-V_{\mathrm{O}}^{\bullet\bullet}-D_{\mathrm{Zr}}^{\prime})^{\times}$) states, respectively.
}
\end{figure}

Figure~\ref{fig:total_defect_fe_vib} shows the temperature dependence of the vibrational contribution to the total defect formation free energy, $\Delta_{\mathrm{f}}F_{\mathrm{tot}}^{\mathrm{vib}}$, corresponding to the formation of one $V_{\mathrm{O}}^{\bullet\bullet}$ and two $D_{\mathrm{Zr}}^{\prime}$ to satisfy charge neutrality.
The results are presented for the separated ($S$), partially associated ($P$), and fully associated ($A$) states, each comprising a different combination of the isolated defects and the dopant--vacancy complexes, as defined in Sec.~\ref{sec:defect_model}.  For Al and Ga in the $S$ state, $\Delta_{\mathrm{f}}F_{\mathrm{tot}}^{\mathrm{vib}}$ increases with temperature and reaches approximately 0.3~eV at 1900~K, indicating vibrational destabilization of the defects. This is because the sum of the positive $\Delta_{\mathrm{f}}F^{\mathrm{vib}}$ values for two $D_{\mathrm{Zr}}^{\prime}$ exceeds the magnitude of the negative $\Delta_{\mathrm{f}}F^{\mathrm{vib}}$ for one $V_{\mathrm{O}}^{\bullet\bullet}$, as shown in Fig.~\ref{fig:dopant_fe}(a). In contrast, for Sc and Y in the $S$ state, $\Delta_{\mathrm{f}}F_{\mathrm{tot}}^{\mathrm{vib}}$ decreases with increasing temperature and reaches approximately $-0.6$ and $-1.2$~eV, respectively, at 1900~K, indicating strong vibrational stabilization. Such substantial differences in $\Delta_{\mathrm{f}}F_{\mathrm{tot}}^{\mathrm{vib}}$ among the dopants demonstrate the importance of lattice vibrations in dopant incorporation during high-temperature sintering.

Regarding the dependence on the association state,  $\Delta_{\mathrm{f}}F_{\mathrm{tot}}^{\mathrm{vib}}$ changes little for Al and Ga. However, it increases substantially as association proceeds from $S$ to $P$ to $A$ for Sc and Y, suggesting that the vibrational contribution disfavors defect association for these dopants. This association behavior is discussed in detail in the next subsection.

\subsection{\label{sec:association}Vibrational contributions to dopant--vacancy association}
\begin{figure}[t]
\centering
\includegraphics[width=\linewidth]{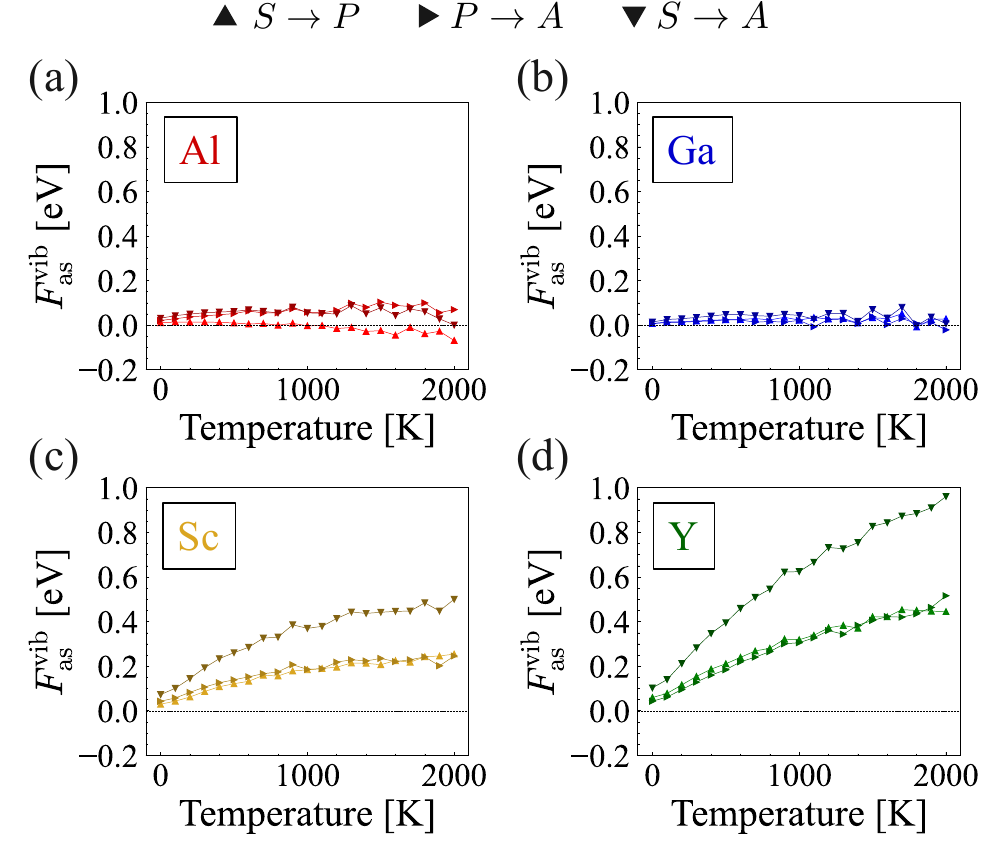}
\caption{
\label{fig:assoc_fe_vib}
 Vibrational contributions to the association free energy, $F_{\mathrm{as}}^{\mathrm{vib}}$, as a function of temperature for (a) Al-, (b) Ga-, (c) Sc-, and (d) Y-doped \ce{BaZrO3}. Upward, rightward, and downward triangles denote the association reactions $S\rightarrow P$, $P\rightarrow A$, and $S\rightarrow A$, respectively. Here, $S$, $P$, and $A$ denote the separated ($D_{\mathrm{Zr}}^{\prime}+V_{\mathrm{O}}^{\bullet\bullet}+D_{\mathrm{Zr}}^{\prime}$), partially associated ($(D_{\mathrm{Zr}}^{\prime}-V_{\mathrm{O}}^{\bullet\bullet})^{\bullet}+D_{\mathrm{Zr}}^{\prime}$), and fully associated ($(D_{\mathrm{Zr}}^{\prime}-V_{\mathrm{O}}^{\bullet\bullet}-D_{\mathrm{Zr}}^{\prime})^{\times}$) states.
}
\end{figure}

From the differences in $\Delta_{\mathrm{f}}F_{\mathrm{tot}}^{\mathrm{vib}}$ among the three different association states in Fig.~\ref{fig:total_defect_fe_vib}, we evaluated the vibrational contributions to the association free energies, $F_{\mathrm{as}}^{\mathrm{vib}}$, for the three reactions, $S\rightarrow P$, $P\rightarrow A$, and $S\rightarrow A$ (Fig.~\ref{fig:assoc_fe_vib}).
For Al and Ga, $F_{\mathrm{as}}^{\mathrm{vib}}$ remains close to zero for all three reactions, reflecting the small differences in $\Delta_{\mathrm{f}}F_{\mathrm{tot}}^{\mathrm{vib}}$ among the association states. In contrast, for Sc and Y, $F_{\mathrm{as}}^{\mathrm{vib}}$ is positive for all three reactions, indicating that lattice vibrations disfavor dopant--vacancy association. In particular, for Y, $F_{\mathrm{as}}^{\mathrm{vib}}$ reaches approximately 0.45~eV at 1900~K for the $S\rightarrow P$ and $P\rightarrow A$ reactions, indicating that lattice vibrations can also have a substantial effect on defect association.

For each dopant, $F_{\mathrm{as}}^{\mathrm{vib}}$ is comparable for the $S\rightarrow P$ and $P\rightarrow A$ reactions, while that for $S\rightarrow A$ is approximately twice as large. This suggests that the first and second dopant associations with an oxygen vacancy produce similar vibrational free-energy changes, with little contribution from cooperative effects between the dopants. A similar trend has also been reported for static association energies \cite{Fujii2026}, suggesting that the oxygen vacancy may screen the electrostatic interactions between the dopants.

\begin{figure}[t]
\centering
\includegraphics[width=\linewidth]{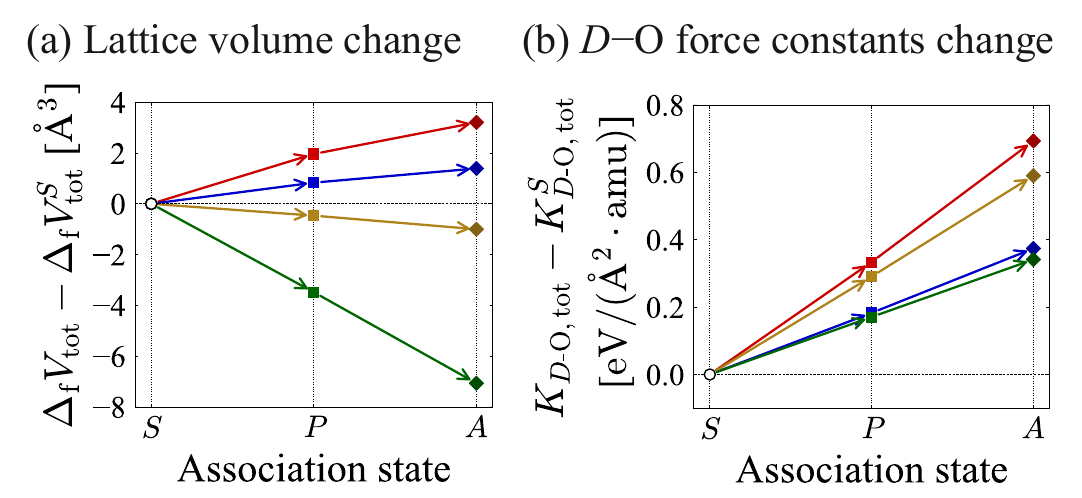}
\caption{
\label{fig:vol_fc_change}
 Changes in (a) the total excess volume, $\Delta_{\mathrm{f}}V_{\mathrm{tot}}-\Delta_{\mathrm{f}}V_{\mathrm{tot}}^{S}$, and (b) the total mass-normalized $D$--O effective force constant, $K_{D-\mathrm{O},\mathrm{tot}}-K_{D-\mathrm{O},\mathrm{tot}}^{S}$, for the separated ($S$), partially associated ($P$), and fully associated ($A$) states in \ce{BaZrO3}. $\Delta_{\mathrm{f}}V_{\mathrm{tot}}$ and $K_{D-\mathrm{O},\mathrm{tot}}$ were obtained by summing the corresponding contributions from the constituent defects in each state. $K_{D-\mathrm{O}}$ was defined for a nearest-neighbor $D$--O pair as $K_{D-\mathrm{O}}=\|\Phi_{\mathrm{eff}}^{D-\mathrm{O}}\|/\sqrt{m_Dm_{\mathrm{O}}}$, where $\Phi_{\mathrm{eff}}^{D-\mathrm{O}}$ is the effective force-constant tensor and $m_D$ and $m_{\mathrm{O}}$ are the atomic masses.  $\Phi_{\mathrm{eff}}^{D-\mathrm{O}}$ was evaluated at 1900~K. Red, blue, yellow, and green symbols represent Al, Ga, Sc, and Y, respectively.
}
\end{figure}

To investigate the structural origin of the dopant dependence of $F_{\mathrm{as}}^{\mathrm{vib}}$, we first examined lattice-volume changes upon defect association. Figure~\ref{fig:vol_fc_change}(a) shows the total excess volume relative to the separated state, $\Delta_{\mathrm{f}}V_{\mathrm{tot}}-\Delta_{\mathrm{f}}V_{\mathrm{tot}}^{S}$, obtained by summing the excess volumes of the constituent defects in each state, analogously to Eq.~(\ref{eq:total_defect_formation}).
As association proceeds from $S$ to $P$ to $A$, the lattice expands for Al and Ga but contracts for Sc and Y. These contrasting volume changes may reflect different local structural relaxations upon association with an oxygen vacancy: partial relief of the lattice contraction induced by isolated Al and Ga and reduction of the lattice expansion induced by isolated Sc and Y.

\begin{figure}[t]
\centering
\includegraphics[width=\linewidth]{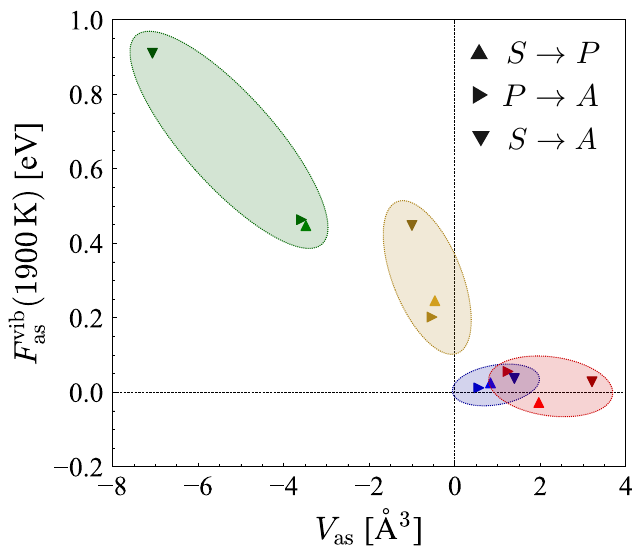}
\caption{
\label{fig:assoc_volume_fe}
 Relationship between the association reaction volume, $V_{\mathrm{as}}$, and the vibrational contribution to the association free energy, $F_{\mathrm{as}}^{\mathrm{vib}}$, at 1900~K. Upward, rightward, and downward triangles denote the association reactions $S\rightarrow P$, $P\rightarrow A$, and $S\rightarrow A$, respectively. Here, $S$, $P$, and $A$ denote the separated ($D_{\mathrm{Zr}}^{\prime}+V_{\mathrm{O}}^{\bullet\bullet}+D_{\mathrm{Zr}}^{\prime}$), partially associated ($(D_{\mathrm{Zr}}^{\prime}-V_{\mathrm{O}}^{\bullet\bullet})^{\bullet}+D_{\mathrm{Zr}}^{\prime}$), and fully associated ($(D_{\mathrm{Zr}}^{\prime}-V_{\mathrm{O}}^{\bullet\bullet}-D_{\mathrm{Zr}}^{\prime})^{\times}$) states. Red, blue, yellow, and green symbols represent Al, Ga, Sc, and Y, respectively. The shaded ellipses highlight the results for each dopant. 
}
\end{figure}

From these volume changes, we obtained the association reaction volumes, $V_{\mathrm{as}}$, for the three association reactions, analogously to Eq.~(\ref{eq:association_free_energy}). Figure~\ref{fig:assoc_volume_fe} shows the relationship between $V_{\mathrm{as}}$ and $F_{\mathrm{as}}^{\mathrm{vib}}$ at 1900~K.
Overall, $F_{\mathrm{as}}^{\mathrm{vib}}$ decreases as $V_{\mathrm{as}}$ increases from Y to Al, consistent with the phonon softening associated with lattice expansion discussed in Sec.~\ref{sec:dopant}. This trend indicates that lattice-volume changes play an important role in determining the vibrational contributions not only to defect formation but also to defect association. For the larger Sc and Y dopants, this volume dependence is also evident among the three association reactions, with more pronounced lattice contraction for $S\rightarrow A$ leading to a larger vibrational penalty for dopant--vacancy association. For the smaller Al and Ga dopants, however, $F_{\mathrm{as}}^{\mathrm{vib}}$ remains close to zero despite the differences in $V_{\mathrm{as}}$ among the association reactions. These results suggest that factors other than lattice-volume changes also contribute to $F_{\mathrm{as}}^{\mathrm{vib}}$.

To understand this behavior, we further examined changes in the effective force constants of nearest-neighbor $D$--O pairs upon association. Here, $K_{D-\mathrm{O}}$ denotes the mass-normalized magnitude of the effective force-constant tensor for a $D$--O pair, and the total contribution, $K_{D-\mathrm{O},\mathrm{tot}}$, was obtained by summing the contributions from the constituent defects in each state, analogously to Eq.~(\ref{eq:total_defect_formation}). Figure~\ref{fig:vol_fc_change}(b) shows the changes in $K_{D-\mathrm{O},\mathrm{tot}}$ relative to the separated state. For all dopants, $K_{D-\mathrm{O},\mathrm{tot}}$ increases as association proceeds from $S$ to $P$ to $A$, suggesting local $D$--O bond stiffening upon association. Furthermore, the dopant--vacancy complexes exhibit shorter $D$--O bonds and larger $K_{D-\mathrm{O}}$ values than the isolated dopant defects (Fig.~S7). This local bond shortening and stiffening would increase the vibrational free energy through phonon hardening. For Sc and Y, lattice contraction and local bond stiffening may both contribute to phonon hardening, leading to an increase in $\Delta_{\mathrm{f}}F_{\mathrm{tot}}^{\mathrm{vib}}$. In contrast, for Al and Ga, phonon hardening due to local bond stiffening may compensate for phonon softening due to lattice expansion, resulting in the small differences in $\Delta_{\mathrm{f}}F_{\mathrm{tot}}^{\mathrm{vib}}$ among the association states. These results suggest that the association-state dependence of $\Delta_{\mathrm{f}}F_{\mathrm{tot}}^{\mathrm{vib}}$ is governed by the combined effects of lattice-volume changes and local $D$--O bond stiffening, which may either reinforce or counteract each other depending on the dopant species.

\subsection{\label{sec:with_static}Total free energies of defect formation and association}
\begin{figure}[t]
\centering
\includegraphics[width=\linewidth]{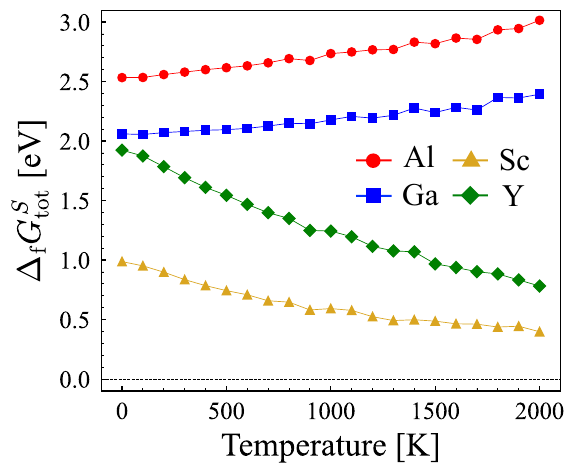}
\caption{
\label{fig:total_defect_fe}
Total defect formation free energy, $\Delta_{\mathrm{f}}G_{\mathrm{tot}}$, as a function of temperature for the separated ($S: D_{\mathrm{Zr}}^{\prime}+V_{\mathrm{O}}^{\bullet\bullet}+D_{\mathrm{Zr}}^{\prime}$) state in Al-, Ga-, Sc-, and Y-doped \ce{BaZrO3}. Red circles, blue squares, yellow triangles, and green diamonds represent Al, Ga, Sc, and Y, respectively.
}
\end{figure}

We evaluated the total defect formation free energy, $\Delta_{\mathrm{f}}G_{\mathrm{tot}}$, by combining the static and vibrational contributions. Figure~\ref{fig:total_defect_fe} shows the temperature dependence of $\Delta_{\mathrm{f}}G_{\mathrm{tot}}$ for the separated state.
At 0~K, where the static contribution dominates, $\Delta_{\mathrm{f}}G_{\mathrm{tot}}$ decreases in the order  $\mathrm{Al}>\mathrm{Ga}\ge\mathrm{Y}\gg\mathrm{Sc}$. With increasing temperature, $\Delta_{\mathrm{f}}G_{\mathrm{tot}}$ increases for Al and Ga but decreases for Sc and Y, reflecting the temperature dependence of $\Delta_{\mathrm{f}}F_{\mathrm{tot}}^{\mathrm{vib}}$. In particular, the difference in $\Delta_{\mathrm{f}}G_{\mathrm{tot}}$ between Ga and Y increases from 0.14~eV at 0~K to 1.53~eV at 1900~K, giving the order $\mathrm{Al}>\mathrm{Ga}\gg\mathrm{Y}>\mathrm{Sc}$. The same dopant order is observed for the partially associated ($P$) and fully associated ($A$) states, with the relative order of Ga and Y reversed from that at 0~K (Fig.~S8). These results indicate that lattice vibrations contribute substantially to the dopant dependence of $\Delta_{\mathrm{f}}G_{\mathrm{tot}}$ at high temperatures.

By accounting for lattice vibrations, the dopant dependence of $\Delta_{\mathrm{f}}G_{\mathrm{tot}}$ at 1900~K is more consistent with the experimental solubility behavior reported for samples sintered at 1600~$^\circ$C. For Al and Ga, secondary-phase formation has been reported at dopant concentrations of 15--20~mol\% \cite{Gilardi2017,Imashuku2009}, whereas Y and Sc can be incorporated into \ce{BaZrO3} at concentrations of up to approximately 30--50~mol\% \cite{Imashuku2010, Yamazaki2011} and 60~mol\% \cite{Hyodo2020}, respectively. The large difference in $\Delta_{\mathrm{f}}G_{\mathrm{tot}}$ between Ga and Y at 1900~K, despite their similar values at 0~K, helps explain their contrasting experimental solubility behavior. 

\begin{figure}[t]
\centering
\includegraphics[width=\linewidth]{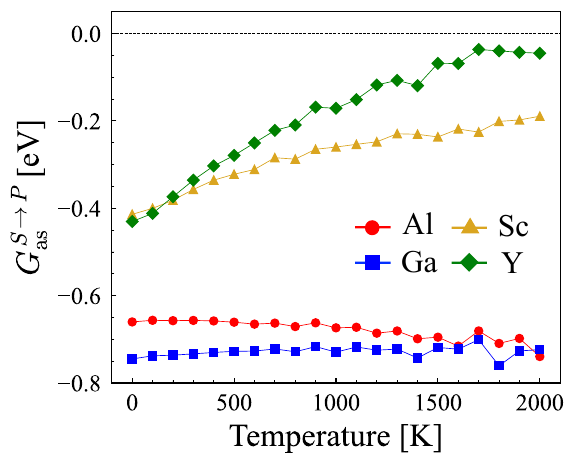}
\caption{
\label{fig:assoc_fe}
 Association free energy, $G_{\mathrm{as}}$, as a function of temperature for the $S\rightarrow P$ reaction in Al-, Ga-, Sc-, and Y-doped \ce{BaZrO3}. Here, $S$ and $P$ denote the separated ($D_{\mathrm{Zr}}^{\prime}+V_{\mathrm{O}}^{\bullet\bullet}+D_{\mathrm{Zr}}^{\prime}$) and partially associated ($(D_{\mathrm{Zr}}^{\prime}-V_{\mathrm{O}}^{\bullet\bullet})^{\bullet}+D_{\mathrm{Zr}}^{\prime}$) states. Red circles, blue squares, yellow triangles, and green diamonds represent Al, Ga, Sc, and Y, respectively.
}
\end{figure}

We then evaluated the relative stability of the association states using the association free energy, $G_{\mathrm{as}}$. Figure~\ref{fig:assoc_fe} shows the temperature dependence of $G_{\mathrm{as}}$ for the $S\rightarrow P$ reaction, while the corresponding results for the $P\rightarrow A$ and $S\rightarrow A$ reactions are shown in Fig.~S9.
For all dopants, $G_{\mathrm{as}}$ remains negative for all three reactions throughout the temperature range of 0--1900~K, indicating that association is thermodynamically favorable. For the $S\rightarrow P$ reaction at 0~K, Al and Ga exhibit relatively strong association with oxygen vacancies, with $G_{\mathrm{as}}$ values of approximately $-0.65$ and $-0.75$~eV, respectively, whereas Sc and Y exhibit weaker association, with values of approximately $-0.4$~eV. With increasing temperature, $G_{\mathrm{as}}$ changes little for Al and Ga but increases for Sc and Y, making the differences among the dopants more pronounced. This trend is observed not only for the $S\rightarrow P$ reaction but also for the other two association reactions.

The temperature dependence of Y--vacancy association is particularly pronounced. Although Y and Sc exhibit similar $G_{\mathrm{as}}$ values of approximately $-0.4$~eV at 0~K for the $S\rightarrow P$ reaction, their values differ markedly at 1900~K, reaching approximately $-0.05$ and $-0.2$~eV, respectively. For Y, the positive vibrational contributions at 1900~K nearly cancel the negative static association energies, leaving $G_{\mathrm{as}}$ close to zero for all three association reactions. These results suggest that lattice vibrations substantially weaken the thermodynamic driving force for dopant--vacancy association in Y-doped \ce{BaZrO3}, potentially altering the defect distribution established during high-temperature sintering.

Overall, lattice vibrations can have substantial effects on defect formation and association, depending on the dopant species. These effects are relatively small for dopants smaller than the host cation (Al and Ga), particularly for defect association, but become more pronounced for larger dopants (Sc and Y), primarily owing to phonon-frequency shifts associated with lattice-volume changes. In particular, for Y, the vibrational contributions to the defect formation and association free energies amount to approximately $-1$ and $+0.4$~eV, respectively, at 1900~K. These contributions are clearly non-negligible compared with the corresponding static energies. Even when lattice vibrations are not explicitly taken into account, it is important to recognize that vibrational effects tend to favor defect formation and weaken dopant--vacancy association for larger dopants at high temperatures.

A limitation of the present study is that only isolated point defects and defect complexes were considered. Although including lattice vibrations brings the dopant dependence of the total defect formation free energy into better agreement with the experimental trends in dopant solubility limits, the effects of lattice vibrations on complex defect configurations at high dopant concentrations remain unclear. In proton-conducting perovskites, replica-exchange Monte Carlo simulations based on static energies have been used to investigate the distributions of dopants and oxygen vacancies \cite{Kasamatsu2020, Hoshino2023}. Incorporating vibrational contributions into such simulations could provide a more accurate microscopic understanding of defect distributions and the factors governing dopant solubility limits at sintering temperatures.

\section{\label{sec:conclusion}Conclusion}
In this study, we systematically investigated the thermodynamics of defect formation and dopant--vacancy association in Al-, Ga-, Sc-, and Y-doped \ce{BaZrO3}, accounting for anharmonic lattice vibrations. Lattice vibrations disfavored defect formation for the smaller Al and Ga dopants but favored it for the larger dopants Sc and Y, particularly for Y. This dopant dependence is primarily attributed to phonon softening or hardening associated with dopant-size-dependent lattice-volume changes. The inclusion of vibrational contributions significantly increased the difference in the total defect formation free energy between Ga and Y at high temperatures, improving qualitative agreement with experimental solubility trends. Lattice vibrations also disfavored dopant--vacancy association for Sc and Y but had little effect for Al and Ga. This contrast can be understood in terms of the interplay between lattice-volume changes and local $D$--O bond stiffening upon association. In particular, for Y, the positive vibrational contributions nearly cancel the negative static association energies at high temperatures. These findings highlight the importance of lattice vibrations in understanding dopant incorporation and defect distributions during high-temperature sintering, both of which may influence proton conductivity in acceptor-doped perovskites.

\section*{Author contributions}
Takuya Naruse: Methodology, Software, Validation, Formal analysis, Investigation, Data curation, Writing -- original draft, Visualization. Yoshihiro Yamazaki: Writing -- review \& editing. Susumu Fujii: Conceptualization, Resources, Writing -- review \& editing, Supervision, Project administration, Funding acquisition.

\section*{Conflicts of interest}
There are no conflicts to declare.

\section*{Data availability}
The data supporting this article are included in the Supporting Information provided at the end of this manuscript, which contains additional computational details, supplementary figures, and a table summarizing the crystal structures of the reference phases.

\section*{Acknowledgements}
We thank S. Kasamatsu for valuable comments. This work was supported by JST FOREST (Grant Number JPMJFR235X) and JSPS KAKENHI (Grant Numbers JP22H04914, JP23K13544, JP26K01218, and JP25K23532). The structure models shown in the figures were visualized using VESTA \cite{Momma2011}.



\balance


\bibliography{rsc} 
\bibliographystyle{rsc} 
\end{document}



\title{Lattice-vibrational effects on defect formation and dopant--vacancy association in acceptor-doped BaZrO$_3$: a stochastic self-consistent harmonic approximation study}

\author{Takuya Naruse}
\email{naruse.takuya.643@m.kyushu-u.ac.jp}
\affiliation{Department of Materials, Kyushu University, Fukuoka 819-0395, Japan}
\author{Yoshihiro Yamazaki}
\affiliation{Department of Materials, Kyushu University, Fukuoka 819-0395, Japan}
\affiliation{Platform of Inter-/Transdisciplinary Energy Research (Q-PIT), Kyushu University, Fukuoka 819-0395, Japan}
\author{Susumu Fujii}
\email{fujii.susumu.878@m.kyushu-u.ac.jp}
\affiliation{Department of Materials, Kyushu University, Fukuoka 819-0395, Japan}
\affiliation{Nanostructures Research Laboratory, Japan Fine Ceramics Center, Nagoya 456-8587, Japan}


\onecolumngrid

\begin{center}
Supporting Information for
\end{center}

\maketitle

\onecolumngrid

\section{\label{sec:dft}DFT calculations}
DFT calculations were carried out using the projector augmented-wave (PAW) method \cite{Blochl1994-ow} with a plane-wave basis set, as implemented in the Vienna Ab initio Simulation Package (VASP) code \cite{Kresse1993-ky,Kresse1996-dr,Kresse1996-gu,Kresse1999-pq}. The exchange-correlation energy was treated using the Perdew–Burke–Ernzerhof functional revised for solids (PBEsol) \cite{Perdew2008}. The PAW potentials for Ba, Zr, O, Al, Ga, Sc, and Y included $5s^2 5p^6 6s^2$, $4s^2 4p^6 4d^2 5s^2$, $2s^2 2p^4$, $3s^2 3p^1$, $3d^{10}4s^2 4p^1$, $3s^2 3p^6 3d^1 4s^2$, and $4s^2 4p^6 4d^1 5s^2$ electrons as valence states, respectively. For the calculations of the reference phases \ce{Ba3Zr2O7} and \ce{Ba$D$2O4} (see Table~\ref{tab:reference_phases} for structural details), the plane-wave cutoff energy was set to 550 eV and the Brillouin zone was sampled using $\Gamma$-centered meshes with grids of $6\times5\times1$ and $3\times3\times3$, respectively. A Gaussian smearing method with a width of 0.03~eV was used in conjunction with the $k$-point sampling. The convergence criteria for the total energy and atomic forces were set to $1.0 \times 10^{-8}$~eV/cell and $5.0 \times 10^{-4}$~eV/\AA, respectively. The dielectric constants required for evaluating $E_\mathrm{corr}$ were calculated by density functional perturbation theory (DFPT) \cite{Gonze1997,Gajdos2006} as implemented in the VASP code. To reduce the computational cost for perfect and defective \ce{BaZrO3} models, the cutoff energy was reduced to 420~eV, only the $\Gamma$-point was used for Brillouin-zone sampling, and the convergence criteria for the total energy and atomic forces were set to $1.0 \times 10^{-5}$~eV/cell and $2.0 \times 10^{-2}$~eV/\AA, respectively \cite{Fujii2026}.

\section{\label{sec:sscha}SSCHA computational procedure}
The effective force constants $\Phi_{\mathrm{eff}}$ were determined self-consistently through the following iterative procedure \cite{Shulumba2017,Roekeghem2021,togo2022}: (1) The force constants obtained from harmonic phonon calculations were used as the initial $\Phi_{\mathrm{eff}}$. (2) A set of 10,000 displaced supercell configurations was sampled from the effective harmonic density matrix $\rho_{H_{\mathrm{eff}}}$ at temperature $T$ using the current $\Phi_{\mathrm{eff}}$. (3) The potential energies and atomic forces of the configurations were evaluated. (4) $\Phi_{\mathrm{eff}}$ were then estimated by linear least-squares fitting to the force--displacement data \cite{Hellman2013,Monacelli2025}. (5) To improve convergence, the estimated $\Phi_{\mathrm{eff}}$ were mixed equally with those from the previous iteration to update $\Phi_{\mathrm{eff}}$. (6) Steps (2)--(5) were repeated until convergence was achieved. The convergence criterion at iteration $i$ was defined as $\left\|\Phi_{\mathrm{eff}}^{(i)}-\Phi_{\mathrm{eff}}^{(i-1)}\right\|/\left\|\Phi_{\mathrm{eff}}^{(i-1)}\right\| < 0.05$. Nonanalytical term corrections \cite{Robert1970} were included using Born effective charge tensors and dielectric constants calculated by DFPT. The supercell sizes for the reference phases (\ce{Ba3Zr2O7} and \ce{Ba$D$2O4}) are listed in Table~\ref{tab:reference_phases}. For \ce{BaZrO3}, the $4\times4\times4$ supercells used for the defect models were not further expanded.

\begin{table}[t]
\centering
\begin{minipage}{0.90\linewidth}
\caption{
Crystal structures of the reference phases. MP ID denotes the Materials Project identifier \cite{Horton2025}, and $N_{\mathrm{atoms}}$ is the number of atoms in the unit cell or supercell. International space-group numbers are given in parentheses. The supercell sizes and corresponding numbers of atoms are those used for the SSCHA calculations.
}
\label{tab:reference_phases}
\small
\renewcommand{\arraystretch}{1.2}
\begin{tabular*}{\linewidth}{@{\extracolsep{\fill}}lccccc@{}}
\toprule
Phase & MP ID & Space group & $N_{\mathrm{atoms}}$ (unit cell) & Supercell size & $N_{\mathrm{atoms}}$ (supercell) \\
\midrule
\ce{Ba3Zr2O7} & mp-755895  & $I4/mmm$ (139) & 24 & $2\times2\times1$ & 96 \\
\ce{BaAl2O4}  & mp-4202    & $P6_3$ (173)   & 56 & $1\times1\times2$ & 112 \\
\ce{BaGa2O4}  & mp-1228877 & $P6_3$ (173)   & 56 & $1\times1\times2$ & 112 \\
\ce{BaSc2O4}  & mp-3564    & $C2/c$ (15)    & 84 & $1\times2\times1$ & 168 \\
\ce{BaY2O4}   & mp-3952    & $Pnma$ (62)    & 28 & $1\times3\times1$ & 84 \\
\bottomrule
\end{tabular*}
\end{minipage}
\end{table}

\begin{figure}[h]
\centering
\includegraphics[width=0.90\linewidth]{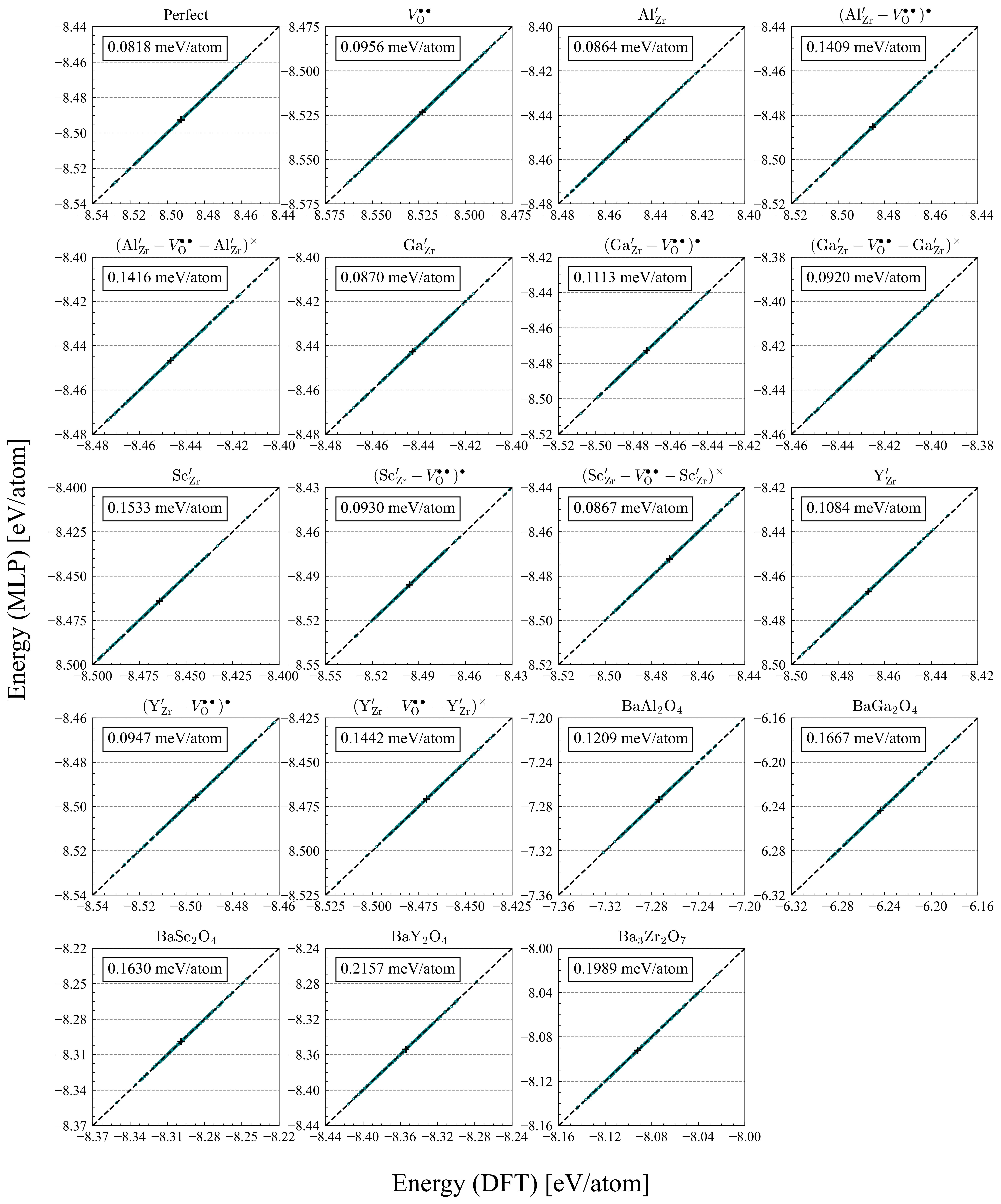}
\caption{
\label{fig:fig_mlp_energy}
Parity plots comparing MLP-predicted and DFT energies per atom for the test dataset of each structural model. The values in the boxes indicate the root-mean-square errors (RMSEs) in meV/atom. The black crosses indicate the ensemble average of the potential energy values for the sampled structures.
}
\end{figure}

\begin{figure}[h]
\centering
\includegraphics[width=0.90\linewidth]{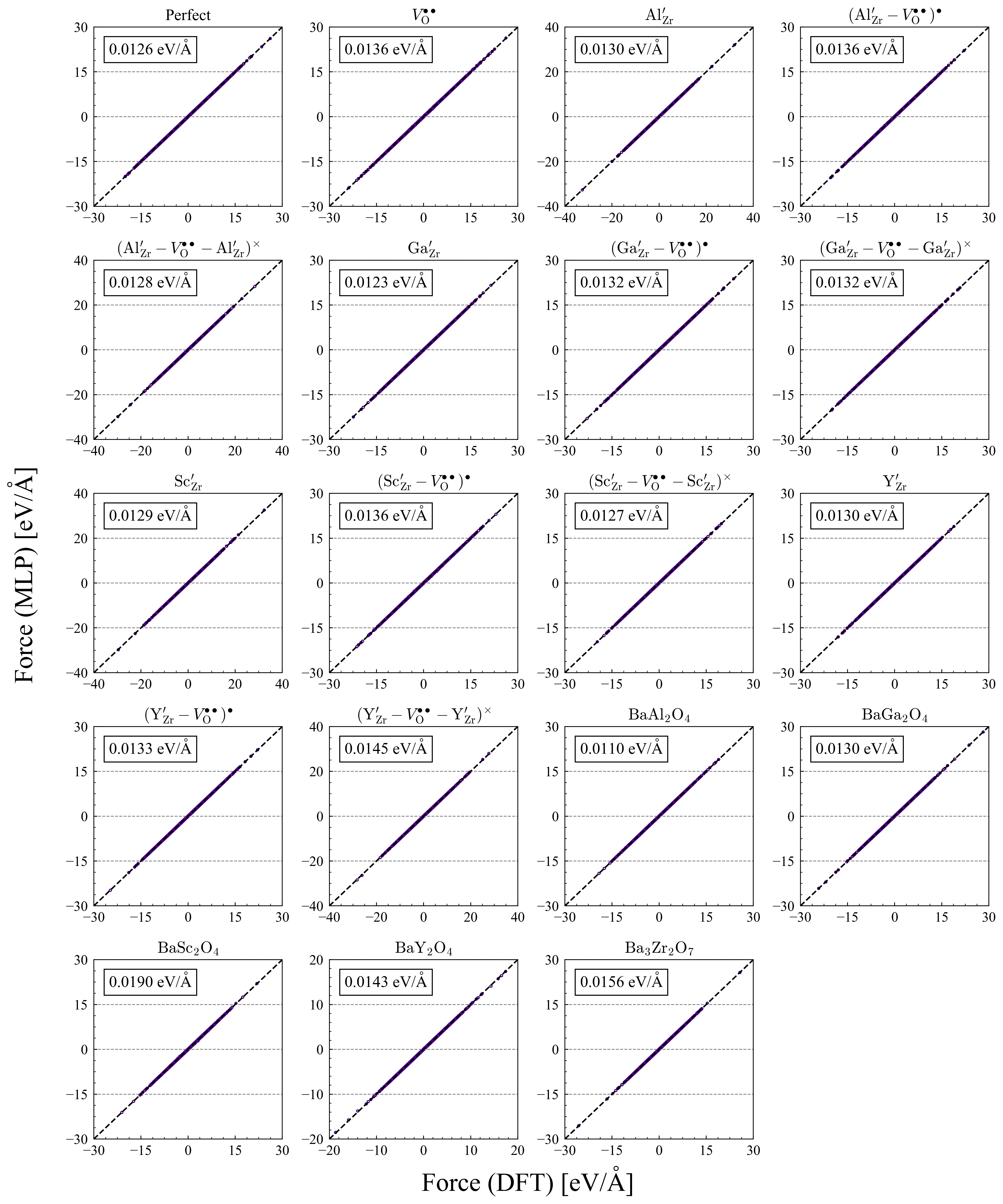}
\caption{
\label{fig:fig_mlp_force}
Parity plots comparing MLP-predicted and DFT atomic-force components for the test dataset of each structural model. The values in the boxes indicate the root-mean-square errors (RMSEs) in eV/\AA.
}
\end{figure}

\begin{figure}[t]
\centering
\includegraphics[width=0.90\linewidth]{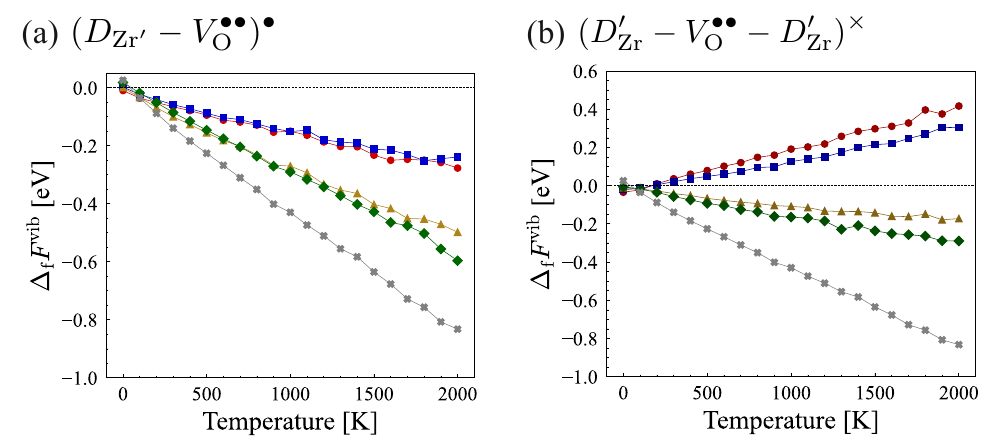}
\caption{
\label{fig:dopant_fe_complex}
Vibrational contributions to the defect formation free energy, $\Delta_{\mathrm{f}}F^{\mathrm{vib}}$, as a function of temperature for (a) $(D_{\mathrm{Zr}}^{\prime}-V_{\mathrm{O}}^{\bullet\bullet})^\bullet$ and (b) $(D_{\mathrm{Zr}}^{\prime}-V_{\mathrm{O}}^{\bullet\bullet}-D_{\mathrm{Zr}}^{\prime})^\times$ in \ce{BaZrO3}, where $D=$ Al, Ga, Sc, Y. Red circles, blue squares, yellow triangles, and green diamonds represent Al, Ga, Sc, and Y, respectively.
}
\end{figure}

\begin{figure}[t]
\centering
\includegraphics[width=\linewidth]{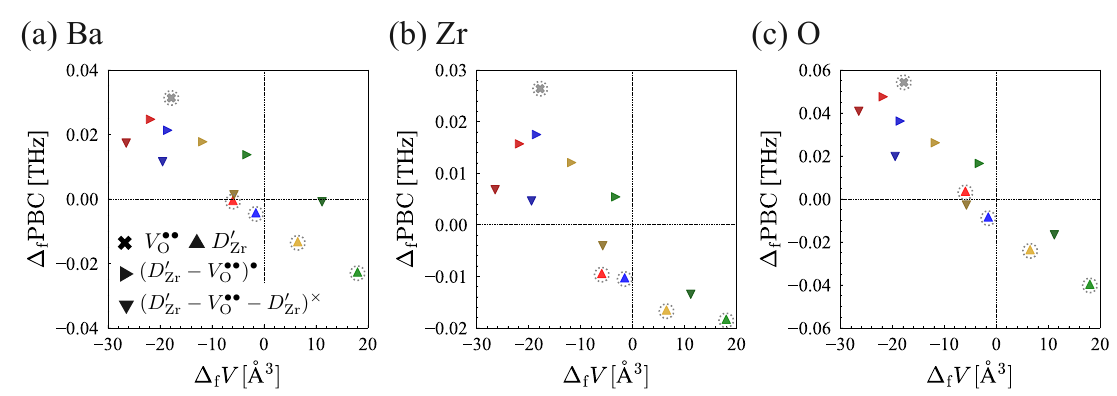}
\caption{
\label{fig:element_pbc_volume}
Relationships between element-resolved phonon band-center (PBC) shifts, $\Delta_{\mathrm{f}}\mathrm{PBC} = \mathrm{PBC}-\mathrm{PBC}_{\mathrm{perf}}$, evaluated at 1900 K, and excess volume, $\Delta_{\mathrm{f}}V = V-V_{\mathrm{perf}}$, both relative to perfect \ce{BaZrO3}, for (a) Ba, (b) Zr, and (c) O. The corresponding Pearson correlation coefficients are $r=-0.8624$, $-0.8286$, and $-0.9273$, respectively. Upward, rightward, and downward triangles denote $D_{\mathrm{Zr}}^{\prime}$, $(D_{\mathrm{Zr}}^{\prime}-V_{\mathrm{O}}^{\bullet\bullet})^\bullet$, and $(D_{\mathrm{Zr}}^{\prime}-V_{\mathrm{O}}^{\bullet\bullet}-D_{\mathrm{Zr}}^{\prime})^\times$, respectively, where $D=$ Al, Ga, Sc, Y. Gray crosses represent the isolated oxygen vacancy $V_{\mathrm{O}}^{\bullet\bullet}$, and the dotted outlines highlight the isolated point defects. Red, blue, yellow, and green symbols represent Al, Ga, Sc, and Y, respectively.
}
\end{figure}

\begin{figure}[t]
\centering
\includegraphics[width=\linewidth]{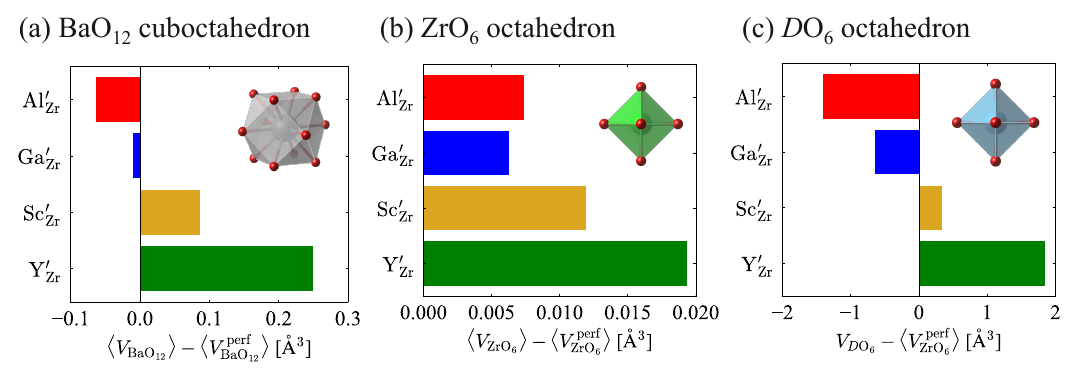}
\caption{
\label{fig:polyhedra_volume}
Changes in the volumes of (a) \ce{BaO12} cuboctahedra, (b) \ce{ZrO6} octahedra, and (c) dopant-centered $D$O$_6$ octahedra for isolated substitutional dopant defects $D_{\mathrm{Zr}}^{\prime}$ in \ce{BaZrO3}, where $D=$ Al, Ga, Sc, Y. In (a) and (b), the volume changes are defined relative to the corresponding average polyhedral volumes in perfect \ce{BaZrO3}, whereas in (c), the $D$O$_6$ volume is referenced to the average \ce{ZrO6} volume in the perfect crystal. Angle brackets denote averages over the corresponding polyhedra. The insets illustrate the three polyhedral geometries. Red, blue, yellow, and green bars represent Al, Ga, Sc, and Y, respectively.
}
\end{figure}

\begin{figure}[t]
\centering
\includegraphics[width=0.90\linewidth]{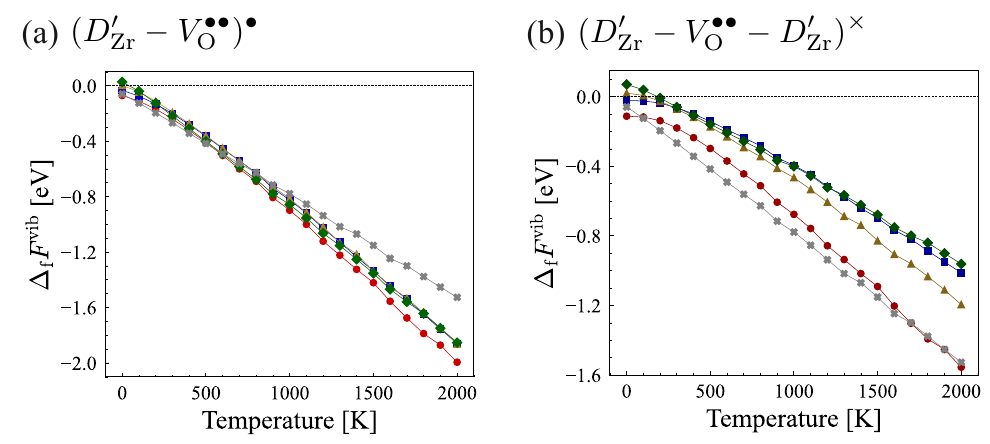}
\caption{
\label{fig:dopant_fe_complex_fixed_cell}
Vibrational contributions to the defect formation free energy, $\Delta_{\mathrm{f}}F^{\mathrm{vib}}$, calculated using structures relaxed only with respect to atomic positions while keeping the lattice parameters fixed. The results are shown as functions of temperature for (a) $(D_{\mathrm{Zr}}^{\prime}-V_{\mathrm{O}}^{\bullet\bullet})^\bullet$ and (b) $(D_{\mathrm{Zr}}^{\prime}-V_{\mathrm{O}}^{\bullet\bullet}-D_{\mathrm{Zr}}^{\prime})^\times$ in \ce{BaZrO3}, where $D=$ Al, Ga, Sc, Y. Red circles, blue squares, yellow triangles, and green diamonds represent Al, Ga, Sc, and Y, respectively.
}
\end{figure}

\begin{figure}[t]
\centering
\includegraphics[width=\linewidth]{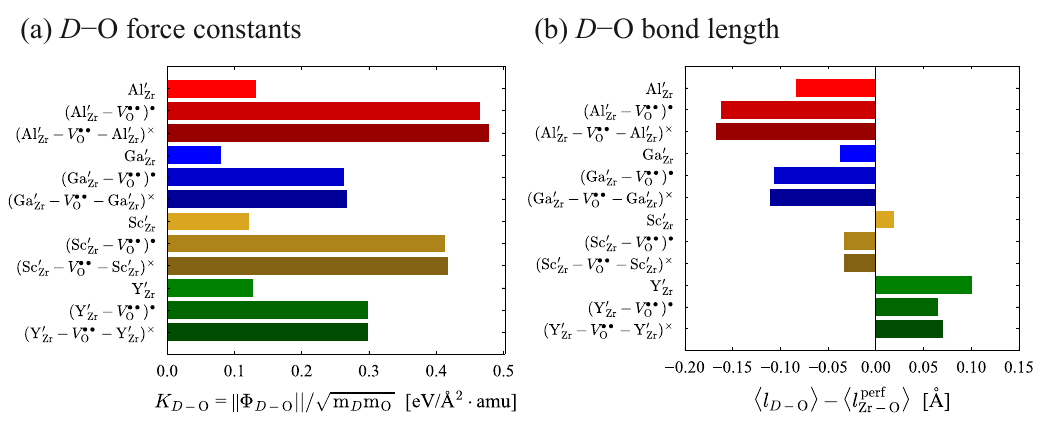}
\caption{
\label{fig:do_fc_bond}
(a) Frobenius norms of the mass-normalized D--O pair effective force constants, $\|\Phi_{\mathrm{eff}}^{D-\mathrm{O}}\|/\sqrt{m_Dm_{\mathrm O}}$, evaluated at 1900 K and (b) D--O bond-length changes relative to perfect \ce{BaZrO3}, $\langle l_{\mathrm{D-O}}\rangle-\langle l_{\mathrm{Zr-O}}^{\mathrm{perf}}\rangle$, with $D=$ Al, Ga, Sc, Y. For each dopant, the bars from top to bottom correspond to $D_{\mathrm{Zr}}^{\prime}$, $P: (D_{\mathrm{Zr}}^{\prime}-V_{\mathrm{O}}^{\bullet\bullet})^\bullet$, and $A: (D_{\mathrm{Zr}}^{\prime}-V_{\mathrm{O}}^{\bullet\bullet}-D_{\mathrm{Zr}}^{\prime})^\times$, respectively. Red, blue, yellow, and green bars represent Al, Ga, Sc, and Y, respectively.
}
\end{figure}

\begin{figure}[t]
\centering
\includegraphics[width=0.90\linewidth]{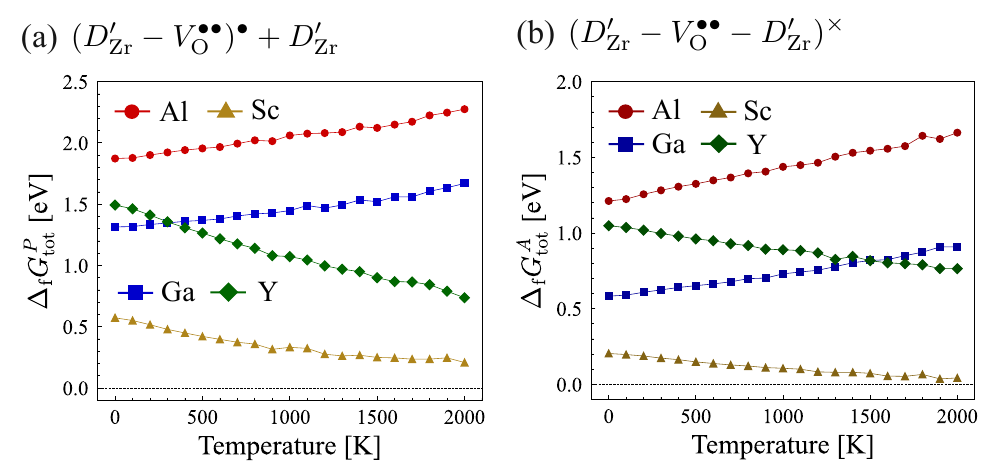}
\caption{
\label{fig:total_defect_fe_remaining}
Total defect formation free energy, $\Delta_{\mathrm{f}} G_{\mathrm{tot}}$, as a function of temperature for (a) the partially associated state ($(D_{\mathrm{Zr}}^{\prime}-V_{\mathrm{O}}^{\bullet\bullet})^\bullet+D_{\mathrm{Zr}}^{\prime}$) and (b) the fully associated state ($(D_{\mathrm{Zr}}^{\prime}-V_{\mathrm{O}}^{\bullet\bullet}-D_{\mathrm{Zr}}^{\prime})^\times$) in Al-, Ga-, Sc-, and Y-doped \ce{BaZrO3}. Red circles, blue squares, yellow triangles, and green diamonds represent Al, Ga, Sc, and Y, respectively.
}
\end{figure}

\begin{figure}[t]
\centering
\includegraphics[width=0.90\linewidth]{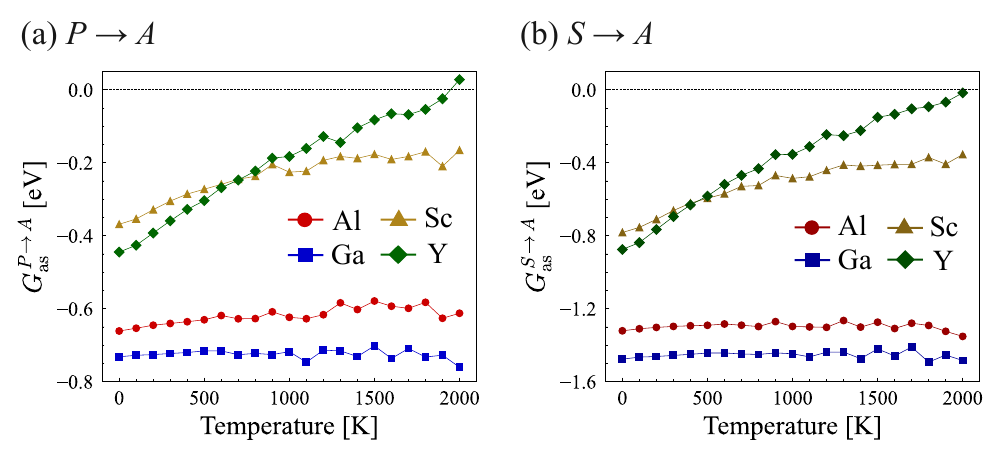}
\caption{
\label{fig:assoc_fe_remaining}
Association free energy, $G_{\mathrm{as}}$, as a function of temperature for (a) the $P\rightarrow A$ reaction and (b) the $S\rightarrow A$ reaction in Al-, Ga-, Sc-, and Y-doped \ce{BaZrO3}. Here, $S$, $P$, and $A$ denote the separated ($D_{\mathrm{Zr}}^{\prime}+V_{\mathrm{O}}^{\bullet\bullet}+D_{\mathrm{Zr}}^{\prime}$), partially associated ($(D_{\mathrm{Zr}}^{\prime}-V_{\mathrm{O}}^{\bullet\bullet})^\bullet+D_{\mathrm{Zr}}^{\prime}$), and fully associated ($(D_{\mathrm{Zr}}^{\prime}-V_{\mathrm{O}}^{\bullet\bullet}-D_{\mathrm{Zr}}^{\prime})^\times$) states. Red circles, blue squares, yellow triangles, and green diamonds represent Al, Ga, Sc, and Y, respectively.
}
\end{figure}

\clearpage

\bibliographystyle{rsc}
\bibliography{rsc}